\documentclass{amsart}
\usepackage{amsfonts,amssymb,amsmath,amsthm}

\usepackage[osf]{Baskervaldx}
\usepackage[vvarbb]{newtxmath}
\usepackage[cal=boondoxo]{mathalfa}

\usepackage{url}
\usepackage{enumerate}
\usepackage{array}
\usepackage{mathtools}
\usepackage[pagebackref=true,colorlinks,]{hyperref}

\usepackage{textcomp}
\usepackage{geometry}
\usepackage{multicol,epsfig}
\usepackage{mathrsfs,bbold}

\input xy
\xyoption{all}
\usepackage[all]{xy}

\usepackage{smartdiagram}
\usepackage{tikz}
\usepackage{tikz-cd}
\usetikzlibrary{matrix,arrows,decorations.pathmorphing}
 
\usepackage{tikz-qtree}
\usepackage{forest}

\usepackage{textcomp}
\usepackage{color}
\usepackage{stmaryrd}
\usepackage{tikz-cd}
\usepackage{setspace}
\usepackage[utf8]{inputenc}
\usepackage[english]{babel}
\usepackage{mathrsfs}

\makeatletter
\newcommand{\leqnomode}{\tagsleft@true}
\newcommand{\reqnomode}{\tagsleft@false}
\makeatother

\theoremstyle{definition}

\theoremstyle{remark}

\numberwithin{equation}{section}

\title[$E_{6(6)}$ EDA from Proto Bialgebroids]{$E_{6(6)}$ Exceptional Drinfel'd Algebra from Proto Bialgebroids}

\author[A. ÇATAL-ÖZER]{AYBİKE ÇATAL-ÖZER\,\orcidlink{0000-0002-5147-6864}}
\address{(A.Ç.) Department of Mathematics, Istanbul Technical University, Maslak, Istanbul, Turkey}
\email{ozerayb[at]itu.edu.tr}
\author[K. DOĞAN]{KEREMCAN DOĞAN\,\orcidlink{0000-0001-7071-8585}}
\address{(K.D.) Department of Mathematics \& Department of Data Science and Analytics, Gebze Technical University, Cumhuriyet, Kocaeli, Turkey}
\email{keremcandogan[at]gtu.edu.tr}
\author[C. YETİŞMİŞOĞLU]{CEM YETİŞMİŞOĞLU\,\orcidlink{0000-0001-5603-614X}}
\address{(C.Y.) School of Engineering and Natural Sciences, Istanbul Medipol University, Kavacık, Istanbul, Turkey}
\email{cem.yetismisoglu[at]medipol.edu.tr}

\date{\today}
\usepackage{epigraph}
\usepackage{orcidlink}

\begin{document}

\pagestyle{headings}
\raggedbottom

\begin{abstract}
String and M theories exhibit symmetry structures beyond those of point-particle theories. While generalized geometry and Lie bialgebroids provide a natural mathematical framework for Poisson-Lie T-duality through Courant algebroids and Drinfel'd doubles, extending this correspondence to U-duality requires a substantial generalization. Exceptional Drinfel'd algebras were introduced as algebraic structures underlying U-duality in exceptional generalized geometry and exceptional field theory. In previous works, we developed a general framework for bialgebroids and proto bialgebroids based on a calculus formalism on algebroids, allowing the underlying vector bundles to be unrelated by conventional vector bundle duality. Elsewhere, we also introduced the notion of exceptional Drinfel'd algebroids as frame independent algebroid counterpart of $SL(5)$ exceptional Drinfel'd algebra which is constructed as the Drinfel'd double of metric-Bourbaki bialgebroids. In the present work, we extend this framework to exceptional Drinfel'd algebroids arising from proto metric-Bourbaki bialgebroids and apply it to the $E_{6(6)}$ exceptional Drinfel'd algebra. For the natural decomposition of the $E_{6(6)}$ exceptional tangent bundle, we construct a metric-Bourbaki bialgebroid whose Drinfel'd double provides a frame independent exceptional Drinfel'd algebroid, with the corresponding exceptional Drinfel'd algebra recovered as its constant-frame realization. The twist automorphism is governed by coupled higher multivector data and leads to generalized Nambu-Poisson-type and mixed compatibility conditions. We further show that alternative decompositions of the same exceptional tangent bundle naturally give rise to proto metric-Bourbaki bialgebroids with non-vanishing $H$- or $R$-twists. These results provide a unified bialgebroid and proto bialgebroid description of the different decompositions underlying the $E_{6(6)}$ exceptional Drinfel'd algebroid.
\end{abstract}

\maketitle

\tableofcontents

\section{Introduction}

Duality symmetries have become one of the central organizing principles of modern string theory and M theory. While conventional differential geometry provides the natural language for point-particle theories, extended objects such as strings and branes require geometric structures capable of incorporating additional gauge degrees of freedom and hidden symmetry groups \cite{hull2007generalised}. Generalized geometry \cite{hitchin2010lectures} and double field theory \cite{hull2009double} provide such a framework for T-duality by replacing the tangent bundle with an enlarged bundle carrying the structure of a Courant algebroid. In particular, Poisson-Lie T-duality admits a beautiful algebraic interpretation in terms of Lie bialgebras and their Drinfel'd doubles \cite{klimvcik1995dual}, while at the geometric level this correspondence extends naturally to Lie bialgebroids whose doubles are Courant algebroids. 

The corresponding extension from T-duality to U-duality is substantially more involved. Exceptional generalized geometry and exceptional field theory replace the generalized tangent bundle by exceptional vector bundles transforming under the split real forms of the exceptional Lie groups $E_{n(n)}$ \cite{Hohm:2013vpa}. Generalized Scherk-Schwarz reductions continue to play a fundamental role in this setting, where the generalized frame fields determine the embedding tensor of the resulting gauged supergravity. This naturally raises the question of whether there exists an analogue of the Lie bialgebra/Drinfel'd double correspondence underlying Poisson-Lie T-duality that is suitable for U-duality. Exceptional Drinfel'd algebras (EDAs), introduced independently by Sakatani \cite{sakatani2020u} and by Malek and Thompson \cite{malek2020poisson}, provide precisely such an algebraic framework, generalizing Drinfel'd doubles to the exceptional setting. A frame independent realization of exceptional Drinfel'd algebras in terms of a bialgebroid structure whose Drinfel'd double reproduces the corresponding exceptional algebroid has, however, remained less developed \cite{bugden2021g, hulik2024algebroids, dereli2021anti}.

Recently, we developed a general framework for bialgebroids \cite{drinfeldpaper} and proto bialgebroids \cite{twistpaper} based on a calculus formalism on algebroids, allowing the two underlying vector bundles to be unrelated by conventional vector bundle duality. If one considers the metric-Bourbaki algebroids, which satisfy all the frequently used algebroid axioms, their Drinfel'd doubles naturally give rise to also a metric-Bourbaki algebroid structure, providing a common framework encompassing Courant algebroids together with many of their generalizations. Within this formalism, twist automorphisms generated by $\beta$-transformations induce new bialgebroids and Drinfel'd doubles governed by Nambu-Poisson structures, leading to the notion of exceptional Drinfel'd algebroids which we introduced in \cite{sofya}. This construction furnishes an algebroid counterpart of exceptional Drinfel'd algebras in a mathematically rigorous and frame independent manner. In \cite{sofya}, we applied the framework of calculus on algebroids and bialgebroids to the $SL(5)$ exceptional Drinfel'd algebra, showing that it admits a realization as an exceptional Drinfel'd algebroid obtained from a metric-Bourbaki bialgebroid through a $\beta$-transformation governed by a Nambu-Poisson trivector.

The purpose of the present paper is to extend the construction of exceptional Drinfel'd algebroids to the general setting of proto bialgebroids and to apply this framework to the $E_{6(6)}$ exceptional Drinfel'd algebra \cite{malek2021e6}, where the relevant vector bundle is $TM \oplus \Lambda^2 T^*M \oplus \Lambda^5 T^*M$. We first review the necessary aspects of proto metric-Bourbaki bialgebroids and the associated calculus formalism, of which the metric-Bourbaki bialgebroids constitute the special case with vanishing $H$- and $R$-twists. We then review how twist automorphisms generate exceptional Drinfel'd algebroids and recall the previously established $SL(5)$ case. The main result is a frame independent realization of the $E_{6(6)}$ exceptional Drinfel'd algebra as an exceptional Drinfel'd algebroid within the proto bialgebroid framework. For the natural decomposition of the exceptional tangent bundle, the constituent bundles form a metric-Bourbaki bialgebroid, while the remaining decompositions naturally involve non-vanishing $H$- or $R$-twists and therefore realize genuine proto metric-Bourbaki bialgebroid structures. In each case, the corresponding Drinfel'd double reproduces the underlying exceptional algebroid structure. This provides a unified treatment of the different decompositions of the $E_{6(6)}$ exceptional tangent bundle within a single proto bialgebroid framework.

The paper is organized as follows. In Section 2 we review proto metric-Bourbaki bialgebroids and calculus formalism in the presence of twists. Section 3 recalls the construction of exceptional Drinfel'd algebroids via twist automorphisms together with the $SL(5)$ example. Section 4 establishes the $E_{6(6)}$ exceptional Drinfel'd algebra as an exceptional Drinfel'd algebroid through a metric-Bourbaki bialgebroid. Section 5 considers the remaining decompositions of the exceptional tangent bundle, showing that they are naturally described by proto metric-Bourbaki bialgebroids in the presence of $H$- and $R$-twists. Finally, Section 6 summarizes the results and discusses future directions.

Throughout the paper, $M$ denotes a smooth manifold and $C^\infty(M)$ its ring of smooth functions. We write $TM$ and $T^* M$ for the tangent and cotangent bundles, respectively, and $\Lambda^p T^* M$ for the bundle of differential $p$-forms. The Lie bracket of vector fields is denoted by $[\cdot,\cdot]_{\text{Lie}}$, and the action of a vector field $V$ on a smooth function $f$ is written as $V(f)$. All vector bundles will be over the same base manifold $M$. Whenever convenient, direct sum decompositions are written explicitly at the level of sections in order to distinguish the individual components. We denote by $\mathcal{L}$, $\iota$ and $d$ the Lie derivative, interior product and exterior derivative, respectively, which satisfy the standard Cartan calculus identities. When the abstract calculus $(\mathcal{L}, \iota, d)$ on algebroids is introduced, the same notation will be used for these standard Cartan calculus operators; the intended meaning will be clear from the corresponding vector bundles and form degrees.

\section{Proto Metric-Bourbaki Bialgebroids}

An algebroid structure on a vector bundle $E$ is specified by a $C^{\infty}M$-linear map $\rho_E: E \to TM$ into the tangent bundle of the base manifold, together with an $\mathbb{R}$-bilinear operation $[\cdot,\cdot]_E: E \times E \to E$, subject to a collection of prescribed conditions. These two maps are known as the anchor and the bracket, respectively. The particular conditions they are required to satisfy depend on the geometric setting under consideration, leading to a wide range of algebroid structures characterized by different names, adjectives, and prefixes, whose usage may vary across the literature. As an example, an algebroid that obeys the right-Leibniz rule
\begin{equation}
[u, f v]_E = f [u, v]_E + \rho_E(u)(f) v \, ,
\label{rightleibnizrule}
\end{equation}
is referred to as an almost-Leibniz algebroid. If, in addition, the anchor preserves the bracket according to
\begin{equation}
\rho_E([u, v]_E) = [\rho_E(u), \rho_E(v)]_{\text{Lie}} \, ,
\label{anchormorphismproperty}
\end{equation}
the almost-Leibniz algebroid is called a pre-Leibniz algebroid. Alternatively, when the bracket of an almost-Leibniz algebroid obeys the Jacobi identity
\begin{equation}
\mathcal{J}_E(u, v, w) := [u, [v, w]_E]_E - [[u, v]_E, w]_E - [v, [u, w]_E]_E = 0 \, ,
\label{jacobiidentity}
\end{equation}
the resulting structure is simply termed a Leibniz algebroid. Every Leibniz algebroid is known to be a pre-Leibniz algebroid. If the bracket of a Leibniz algebroid is furthermore anti-symmetric, one obtains a Lie algebroid; the corresponding notions of almost- and pre-Lie algebroids can be introduced analogously. The tangent bundle $TM$, endowed with the Lie bracket $[\cdot,\cdot]_{\text{Lie}}$ and the identity map as its anchor, provides the canonical example of a Lie algebroid. When the symmetric part of the bracket is not fixed, unlike in the case of Lie algebroids, the left-Leibniz rule
\begin{equation}
[f u, v]_E = f [u, v]_E - \rho_E(v)(f) u + L_E(f, u, v)
\label{leftleibnizrule}
\end{equation}
constitutes a condition independent of the right-Leibniz rule \eqref{rightleibnizrule}. Here, $L_E: C^{\infty}M \times E \times E \to E$ denotes a map satisfying suitable $C^{\infty}M$-linearity properties and is referred to as the locality operator \cite{dereli2021metric}. Algebroids obeying the left-Leibniz rule are called local algebroids \cite{baraglia2012leibniz}. An algebroid for which the symmetric part of the bracket admits a decomposition of the form
\begin{equation}
[u, v]_E + [v, u]_E = \mathbb{D}_E g_E(u, v) \, ,
\label{symmetricpart}
\end{equation}
is referred to as an almost-Bourbaki algebroid \cite{ccatal2022pre}. Here, $g_E: E \times E \to \mathbb{E}$ is a $C^{\infty}M$-bilinear map taking values in a vector bundle $\mathbb{E}$, which will be called an $\mathbb{E}$-valued metric without requiring it to be non-degenerate, while $\mathbb{D}_E: \mathbb{E} \to E$ is a first-order differential operator. Almost- and pre-Bourbaki algebroids may be introduced analogously, and every almost-Bourbaki algebroid is automatically local. Given an $\mathbb{E}$-valued metric $g_E$, one may further consider the metric-invariance property
\begin{equation}
\mathbb{L}^E_u g_E(v, w) = g_E([u, v]_E, w) + g_E(v, [u, w]_E) \, ,
\label{metricinvarianceproperty}
\end{equation}
where $\mathbb{L}^E: E \times \mathbb{E} \to \mathbb{E}$ is a first-order differential operator. We use the prefix ``metric'' for algebroids that satisfy this metric-invariance property.

A \textit{metric-Bourbaki algebroid} consists of a septet $(E, \rho_E, [\cdot,\cdot]_E, \mathbb{E}, g_E, \mathbb{D}_E, \mathbb{L}^E)$ obeying the right-Leibniz rule \eqref{rightleibnizrule}, the Jacobi identity \eqref{jacobiidentity}, the symmetric part decomposition \eqref{symmetricpart}, and the metric invariance property \eqref{metricinvarianceproperty} \cite{ccatal2022pre}. Such algebroids are automatically local, and their anchors necessarily satisfy the bracket morphism property. The Courant algebroid arises as a particular case when $\mathbb{E} = C^{\infty}M$, $g_E$ is non-degenerate, and $\mathbb{D}_E = g_E^{-1} d g_E$, with $d$ denoting the usual exterior derivative. On the other hand, setting the metric $g_E$ to zero yields a Lie algebroid. The metric-Bourbaki framework further encompasses a broad range of structures, including metric, generalized Courant, higher Courant, $E$-Courant, conformal Courant, $AV$-Courant, Jacobi, omni-Lie, higher omni-Lie algebroids and $G$-algebroids \cite{ccatal2022pre}.

A bialgebroid is a pair of algebroids $(A, Z)$ whose respective algebroid structures satisfy an appropriate set of compatibility conditions \cite{drinfeldpaper}. Under these conditions, the direct sum
\begin{equation}
    E = A \oplus Z
\end{equation}
inherits an algebroid structure, known as the Drinfel'd double, such that both $A$ and $Z$ are realized as subalgebroids. The prototypical examples of bialgebroids are Lie bialgebroids \cite{mackenzie1994lie}, which consist of a pair of dual Lie algebroids~$(A, A^*)$ subject to the compatibility condition
\begin{equation}
     d^*[U, V]_A = \mathcal{L}_U d^* V - \mathcal{L}_V d^* U \, .
\label{liebialgebroidcompatibility}
\end{equation}
Here, $\mathcal{L}$ denotes the Lie derivative induced by the bracket on $A$, while $d^*$ is the exterior derivative associated with the bracket on $A^*$, in analogy with the standard constructions of the Lie derivative and exterior derivative. The bracket on the corresponding Drinfel'd double takes the form
\begin{equation}
    [U + \omega, V + \eta]_{A \oplus A^*} = [U, V]_A + \mathcal{L}^*_{\omega} V - \mathcal{L}^*_{\eta} U + d^* \iota^*_{\eta} U \oplus [\omega, \eta]_{A^*} + \mathcal{L}_U \eta - \mathcal{L}_V \omega + d \iota_V \omega \, ,
\label{liebialgebroiddrinfeldouble}
\end{equation}
and gives rise to a Courant algebroid \cite{liu1997manin}. Here, $\mathcal{L}^*$ denotes the Lie derivative associated with the bracket on~$A^*$, defined analogously to the usual Lie derivative, whereas $\iota^*_{\eta} U := \iota_U \eta$. Since the constituents $A$ and $A^*$ of a Lie bialgebroid are dual to the other in the ordinary sense as vector bundles, all these maps are canonically determined. For a general bialgebroid $(A, Z)$, however, such a canonical construction is no longer available, and the relevant maps must instead be specified separately, 
\begin{align}
    &\mathcal{L}: A \times Z \to Z \, , \qquad \qquad \iota: A \times Z \to \mathcal{Z} \, , \qquad \qquad d: \mathcal{Z} \to Z \, , \nonumber\\
    &\tilde{\mathcal{L}}: Z \times A \to A \, , \qquad \qquad \tilde{\iota}: Z \times A \to \mathcal{A} \, , \qquad \qquad \tilde{d}: \mathcal{A} \to A \, ,
\end{align}
for some vector bundles $\mathcal{A}$ and $\mathcal{Z}$. Consequently, the construction of these maps is less straightforward than in the standard dual setting. We refer to the triplet $(\mathcal{L}, \iota, d)$ as a calculus on $A$, while $(\tilde{\mathcal{L}}, \tilde{\iota}, \tilde{d})$ will be called a tilde-calculus on $Z$. In analogy with \eqref{liebialgebroiddrinfeldouble}, these structures can be used to define a bracket on $E = A \oplus Z$:
\begin{align}
    [U + \omega, V + \eta]_{A \oplus Z} = [U, V]_A + \tilde{\mathcal{L}}_{\omega} V - \tilde{\mathcal{L}}_{\eta} U + \tilde{d} \tilde{\iota}_{\eta} U \oplus [\omega, \eta]_Z + \mathcal{L}_U \eta - \mathcal{L}_V \omega + d \iota_V \omega \, ,
\label{fullbracket}
\end{align}
together with the anchor
\begin{equation}
    \rho_E = \rho_A \oplus \rho_Z \, .
\end{equation}

For bialgebroids, both individual algebroids $A$ and $Z$ are subalgebroids for the Drinfel'd double $E = A \oplus Z$. If we remove this restriction, then we would need proto bialgebroids \cite{twistpaper}. First instance of proto bialgebroids are proto Lie bialgebroids \cite{roytenberg2002quasi}, which are defined as a pair of almost-Lie algebroids satisfying certain conditions whose Drinfel'd double is still a Courant algebroid. In the case of proto bialgebroids, the bracket on the Drinfel'd double is referred to as the Roytenberg bracket which takes of the form
\begin{align}
    [U + \omega, V + \eta]_E = [U, V]_A + \tilde{\mathcal{L}}_{\omega} V + \tilde{\mathcal{K}}_{\eta} U + R(\omega, \eta) \oplus [\omega, \eta]_Z + \mathcal{L}_U \eta + \mathcal{K}_V \omega + H(U, V) \, ,
\label{twistedfullbracket}
\end{align}
where the mixed operators are defined by
\begin{equation}
    \mathcal K_V\omega=-\mathcal L_V\omega+d\iota_V\omega\, ,\qquad
    \tilde{\mathcal K}_\eta U=-\tilde{\mathcal L}_\eta U+\tilde d\tilde\iota_\eta U\, .
\end{equation}
The remaining maps are called the $H$- and $R$-twists
\begin{equation}
    H: A \times A \to Z \, , \qquad \qquad R: Z \times Z \to A \, .
\end{equation}
Similarly to the untwisted case, the anchor is given by
\begin{equation}
    \rho_E = \rho_A \oplus \rho_Z \, .
\end{equation}

One may then ask under which conditions this bracket possesses the properties introduced at the beginning of this section. Here, we present these conditions below following our earlier work \cite{twistpaper}. Imposing these requirements determines both the properties that the individual maps must obey and the compatibility conditions relating the two sets of structures. For instance, the right- and left-Leibniz rules \eqref{rightleibnizrule} must hold separately for both $A$ and $Z$, while the following linearity conditions must also be satisfied:
\begin{align}
    \Delta^{(1)}_{\mathcal{L}}(f, V, \omega) &= \Delta_d(f, \iota_V \omega) \, , \qquad \qquad \qquad \Delta^{(2)}_{\mathcal{L}}(f, V, \omega) = \rho_A(V)(f) \omega \, , \nonumber\\
    \Delta^{(1)}_{\iota}(f, V, \omega) &= 0 \, , \qquad \qquad \qquad \qquad \qquad \ \Delta^{(2)}_{\iota}(f, V, \omega) = 0 \, .
\label{linearityconditions}
\end{align}
Moreover, the twists should satisfy
\begin{align}
    &H(U, f V) = f H(U, V) \, , \qquad \qquad \qquad \qquad \quad \ R(\omega, f \eta) = f R(\omega, \eta) \, , \nonumber\\
    &\Delta_H^{(1)}(f, U, V) = \text{pr}_Z L_E(f, U, V) \, , \qquad \qquad \qquad \Delta_R^{(1)}(f, \omega, \eta) = \text{pr}_A L_E(f, \omega, \eta) \, .
\end{align}
Here, the symbol map $\Delta_{\Phi}^{(i)}$ for a first-order differential operator $\Phi$ measures the non-tensoriality in the $i$th entry, \textit{i.e.} 
\begin{equation}
     \Delta_{\Phi} (f, u) := \Phi(f u) - f \Phi(u) \, .
\label{symbolmapdefinition}
\end{equation}

Calculus conditions coming from the Jacobi identity serve also as compatibility conditions for the proto bialgebroids as opposed to bialgebroids since now they mix both calculus and tilde-calculus elements together:
\begin{align}
    \mathcal{L}_U \mathcal{L}_V \mu - \mathcal{L}_V \mathcal{L}_U \mu - \mathcal{L}_{[U, V]_A} \mu &= -H(U, \tilde{\mathcal{K}}_\mu V) + H(V, \tilde{\mathcal{K}}_\mu U) + [H(U, V), \mu]_Z \, , \nonumber\\
    \mathcal{L}_U d \iota_W \eta - d \iota_{[U, W]_A} \eta - d \iota_W \mathcal{L}_U \eta &= - H(U, \tilde{d} \tilde{\iota}_\eta W) + d_H g_H(\tilde{\mathcal{K}}_\eta U, W) + \mathbb{D}_Z g_Z(H(U, W), \eta) \, , \nonumber\\
    \mathcal{L}_W d \iota_V \omega - d \iota_W d \iota_V \omega &= H(\tilde{d} \tilde{\iota}_\omega V, W) \, .
\label{calculusconditionstwisted}
\end{align}
For an operator $\Phi:Z\to Z$, its derivator is defined by
\begin{equation}
    \mathcal D^Z_\Phi(\eta,\mu)=\Phi[\eta,\mu]_Z-[\Phi\eta,\mu]_Z-[\eta,\Phi\mu]_Z\, .
\end{equation}
Jacobi compatibility conditions read
\begin{align}
    \mathcal{D}^Z_{\mathcal{L}_U}(\eta, \mu) &= \mathcal{L}_{\tilde{\mathcal{K}}_{\eta} U} \mu + \mathcal{K}_{\tilde{\mathcal{K}}_{\mu} U} \eta - H(U, R(\eta, \mu)) \, , \label{comp1twist} \\
    \mathcal{L}_{\tilde{d} \tilde{\iota}_{\eta} U} \mu &= - [d \iota_U \eta, \mu]_Z \, , \label{comp2twist} \\
    d \iota_{\tilde{\mathcal{L}}_{\omega} W} \eta - d \iota_{\tilde{d} \tilde{\iota}_{\eta} W} \omega + d \iota_W [\omega, \eta]_Z &= \mathbb{D}_Z g_Z(d \iota_W \eta, \omega) - \mathbb{D}_Z g_Z(\mathcal{K}_W \omega, \eta) - d_H g_H(R(\omega, \eta), W) \, . \label{comp3twist} 
\end{align}
Moreover, the brackets on $A$ and $Z$ need not satisfy the Jacobi identity, with
\begin{equation}
    \mathcal{J}_A(U, V, W) = - \tilde{\mathcal{K}}_{H(V, W)} U + \tilde{\mathcal{L}}_{H(U, V)} W + \tilde{\mathcal{K}}_{H(U, W)} V \, .
    \label{jacobicondition}
\end{equation}
In addition to these conditions, we get an extra one which is trivially satisfied for bialgebroids in the absence of twists:
\begin{equation}
    H(U, [V, W]_A) - H([U, V]_A, W) - H(V, [U, W]_A) = - \mathcal{L}_U H(V, W) + \mathcal{K}_W H(U, V) + \mathcal{L}_V H(U, W) \, .
\end{equation}
If the symmetric parts of the twists can be similarly decomposed like in Equation \eqref{symmetricpart}
\begin{equation}
    H(U, V) + H(V, U) = d_H g_H(U, V) \, , \qquad \quad R(\omega, \eta) + R(\eta, \omega) = d_R g_R(\omega, \eta) \, , 
\end{equation}
for some maps
\begin{align}
    g_H: & \ A \times A \to \mathscr{Z} \, , \qquad \qquad \qquad d_H: \mathscr{Z} \to Z \, , \nonumber\\
    g_R: & \ Z \times Z \to \mathscr{A} \, , \qquad \qquad \qquad d_R: \mathscr{A} \to A \, ,
\end{align}
we have
\begin{align}
    g_E(U + \omega, V + \eta) &= g_A(U, V) \oplus \tilde{\iota}_\omega V + \tilde{\iota}_\eta U \oplus g_R(\omega, \eta) \oplus g_Z(\omega, \eta) \oplus \iota_U \eta + \iota_V \omega \oplus g_H(U, V) \, , \nonumber\\
    \mathbb{E} &= \mathbb{A} \oplus \mathcal{A} \oplus \mathscr{A} \oplus \mathbb{Z} \oplus \mathcal{Z} \oplus \mathscr{Z} \, , \nonumber\\
    \mathbb{D}_E &= \mathbb{D}_A \oplus \tilde{d} \oplus d_R \oplus \mathbb{D}_Z \oplus d \oplus d_H \, .
\end{align}
For the metric-invariance property, we observe that both $A$ and $Z$ need not satisfy metric-invariance
\begin{align}
    \mathbb{L}_U \left[ g_A(V, W) \oplus g_H(V, W) \right] &= g_A([U, V]_A, W) + g_A(V, [U, W]_A) \oplus \tilde{\iota}_{H(U, V)} W + \tilde{\iota}_{H(U, W)} V \oplus 0 \nonumber\\
    & \quad \oplus 0 \oplus \iota_W H(U, V) + \iota_V H(U, W) \oplus g_H([U, V]_A, W) + g_H(V, [U, W]_A) \, .
\label{twistedmetricinv}
\end{align}
Moreover the metric-invariance compatibility conditions read
\begin{align}
    \mathbb{L}_U (\tilde{\iota}_\mu V \oplus \iota_V \mu) &= g_A(V, \tilde{\mathcal{K}}_\mu U) \oplus \tilde{\iota}_\mu [U, V]_A + \tilde{\iota}_{\mathcal{L}_U \mu} V \oplus g_R(H(U, V), \mu) \nonumber\\
    & \quad \oplus g_Z(H(U, V), \mu) \oplus \iota_{[U, V]_A} \mu + \iota_V \mathcal{L}_U \mu \oplus g_H(V, \tilde{\mathcal{K}}_\mu U) \, ,  \label{metricinvcond1twist} \\
    \mathbb{L}_U \left[ g_R(\eta, \mu) \oplus g_Z(\eta, \mu) \right] &= 0 \oplus \tilde{\iota}_\mu \tilde{\mathcal{K}}_\eta U + \tilde{\iota}_\eta \tilde{\mathcal{K}}_\mu U \oplus g_R(\mathcal{L}_U \eta, \mu) + g_R(\eta, \mathcal{L}_U \mu) \nonumber\\ 
    & \quad \oplus g_Z(\mathcal{L}_U \eta, \mu) + g_Z(\eta, \mathcal{L}_U \mu) \oplus \iota_{\tilde{\mathcal{K}}_\eta U} \mu + \iota_{\tilde{\mathcal{K}}_\mu U} \eta \, . \label{metricinvcond2twist}
\end{align}
The duals of all of above properties should be also included. 

A pair $(A, Z)$ equipped with brackets, calculus, tilde-calculus and twists satisfying all the compatibility conditions together with their duals presented in this section is called a \textit{proto metric-Bourbaki bialgebroid}, where their Drinfel'd double is a metric-Bourbaki algebroid \cite{twistpaper}. Such doubles can be induced via a twist procedure $\Psi$, and we will also call such metric-Bourbaki algebroids coming from the Drinfel'd double of a proto metric-Bourbaki bialgebroid as exceptional Drinfel'd algebroids. Yet, as we will see shortly in the next section, the twists might not be solely of the form a $\beta$-transformation $\Psi_{\Pi}$, but rather a combination of the frame change $\Psi_m$ and a $\beta$-transformation~$\Psi_{\Pi}$, possibly also with a lower-triangular transformation. The duality perspective already dictates that by changing the roles of the vector bundles $A$ and $Z$, one has to consider the $B$-transformations instead of the $\beta$-transformations, which are completely analogous in our formalism where all possible twist combinations can be investigated in an equal setting. In the untwisted setting with $H = R = 0$, a pair of metric-Bourbaki algebroids $(A, Z)$ together with calculus and tilde-calculus elements is referred to as a \textit{metric-Bourbaki bialgebroid}, provided that the compatibility conditions described above are fulfilled \cite{drinfeldpaper}. The associated Drinfel'd double again carries the structure of a metric-Bourbaki algebroid. This framework encompasses several familiar classes of bialgebroids. In particular, Lie bialgebroids give rise to Courant algebroids through their Drinfel'd doubles, while the doubles of generalized Lie bialgebroids and $E$-Lie bialgebroids yield generalized Courant algebroids and $E$-Courant algebroids, respectively.

\section{Exceptional Drinfel'd Algebroids via Twist Automorphisms}

Exceptional Drinfel'd algebras were formulated independently at approximately the same time by Sakatani \cite{sakatani2020u} and Malek and Thompson \cite{malek2020poisson}, with the two constructions being essentially equivalent. They extend the notion of the Drinfel'd double of Lie bialgebras to a framework designed to accommodate non-abelian generalizations of U-duality, where here and in \cite{sofya}, we follow former's formulation. Compactifying 11-dimensional supergravity on an $n$-dimensional torus gives rise to the split real form $E_{n(n)}$ of the exceptional group as the symmetry group. The most elementary realization is associated with $SL(5)$ \cite{Berman:2011jh}. Owing to the isomorphism $SL(5) \simeq E_{4(4)}$, this symmetry group arises naturally in the compactification on a 4-dimensional torus. For a 4-dimensional Lie group~$M$, the vector bundle relevant to the corresponding geometric description is then given by
\begin{equation}
    E = A \oplus Z = TM \oplus \Lambda^2 T^*M \, .
\end{equation}
Inspired by the construction underlying Poisson-Lie T-duality, and building directly on the approach developed in the seminal work of Sfetsos \cite{sfetsos1998canonical}, Sakatani \cite{sakatani2020u} formulates the algebraic structure, $SL(5)$ exceptional Drinfel'd algebra, through the following relations:
\begin{align}
    T_a \circ T_b &= f_{a b}{}^c T_c \, , \nonumber\\
    T_a \circ T^{b_1 b_2} &= f_a{}^{b_1 b_2 c} T_c + 2 f_{a c}{}^{\left[ b_1 \right.} T^{\left. b_2 \right] c} \, , \nonumber\\
    T^{a_1 a_2} \circ T_b &= - f_b{}^{a_1 a_2 c} T_c + 3 f_{\left[ c_1 c_2 \right.}{}^{\left[ a_1 \right.} \delta_{b]}^{\left. a_2 \right]} T^{c_1 c_2} \, , \nonumber\\
    T^{a_1 a_2} \circ T^{b_1 b_2} &= -2 f_d{}^{a_1 a_2\left[ b_1 \right.} T^{\left. b_2 \right] d} \, ,
\label{sl5eda}
\end{align}
with the algebraic data required to obey a corresponding collection of constraints.

In \cite{sofya}, we introduced \textit{exceptional Drinfel'd algebroids} for bialgebroid structures on $E = A \oplus Z$ obtained through a twisting procedure, motivated by their role as natural algebroid extensions of exceptional Drinfel'd algebras. More precisely, these structures are metric-Bourbaki algebroids realized as Drinfel'd doubles of metric-Bourbaki bialgebroids and generated through a $\beta$-transformation associated with Nambu-Poisson structures. This construction parallels the standard relation between (triangular) Lie bialgebroids and Courant algebroids. Indeed, Courant algebroids arise as Drinfel'd doubles of Lie bialgebroids, for which a Lie algebroid structure on the dual bundle~$A^*$, and in particular on $T^*M$, may be naturally generated by a Poisson bivector. Our framework reproduces this familiar construction upon taking $Z = A^*$. Moreover, for $Z = \Lambda^2 T^*M$ our construction yields the algebroid version of the $SL(5)$ exceptional Drinfel'd algebra. The resulting definition therefore provides the upper-right corner of the following diagram, extending the passage from Lie bialgebras to Lie bialgebroids into an exceptional framework that relates exceptional Drinfel'd algebras to exceptional Drinfel'd algebroids and is naturally adapted to U-duality:

\[\begin{tikzcd}
	\mbox{Courant algebroid of a (proto) Lie bialgebroid} &&& \mbox{Exceptional Drinfel'd algebroid} \\
	\\
	\mbox{Drinfel'd double of a (proto) Lie bialgebra} &&& \mbox{Exceptional Drinfel'd algebra}
	\arrow[from=1-1, to=1-4]
	\arrow[from=3-1, to=1-1]
	\arrow["\mbox{T to U duality}"', from=3-1, to=3-4]
	\arrow[from=3-4, to=1-4]
\end{tikzcd}\]

The construction reviewed above corresponds to the bialgebroid case, in which the constituent bundles are subalgebroids of the Drinfel'd double. In the present work, we extend the framework of exceptional Drinfel'd algebroids to the proto bialgebroid setting introduced in Section 2 while the twist automorphisms are also extended via frame-changes and lower-triangular transformations. This extension is motivated by the analogous passage from Lie bialgebroids to proto Lie bialgebroids, for which the constituent bundles need not separately close under the bracket of the double and the corresponding failures of closure are encoded by $H$- and $R$-twists. From this perspective, one may envisage an exceptional counterpart of the classical correspondence, in which exceptional Drinfel'd algebroids arise not only as Drinfel'd doubles of bialgebroids, but more generally as Drinfel'd doubles of proto bialgebroids. The~$E_{6(6)}$ construction considered in this paper provides a concrete realization of this extended picture: different decompositions of the exceptional tangent bundle lead either to a metric-Bourbaki bialgebroid or to \textit{proto} metric-Bourbaki bialgebroids with non-vanishing $H$- or $R$-twists, while the corresponding doubles reproduce the same underlying exceptional algebroid structure.

We further demonstrated in \cite{sofya} that the $SL(5)$ exceptional Drinfel'd algebra can be realized explicitly within this framework as a metric-Bourbaki algebroid obtained from the Drinfel'd double of a metric-Bourbaki bialgebroid. The underlying structure is generated by a $\beta$-transformation specified by the Nambu-Poisson trivector 
\begin{equation}
\Pi_3: \Lambda^2 T^*M \longrightarrow TM \, .
\end{equation}
Under this twisting procedure, the Koszul bracket and the tilde-calculus on $\Lambda^2T^*M$ are induced by the twist, whereas the Nambu-Poisson condition guarantees the preservation of the relevant bracket structures by $\Pi_3$, or equivalently, the vanishing of the resulting $R$-twist. Restricting this frame independent algebroid formulation to a suitable frame characterized by constant structure functions reproduces the $SL(5)$ exceptional Drinfel'd algebra. The $SL(5)$ construction thus plays, in the exceptional setting, a role analogous to the standard correspondence among Poisson structures, Lie bialgebroids, and their Courant algebroid doubles. In particular, the commutation relations are obtained from the frame components of the brackets together with those of the calculus and tilde-calculus elements, whereas the associated constraints follow from the corresponding compatibility conditions.

Now, we continue with the details of the twist procedure to induce exceptional Drinfel'd algebroids. In \cite{twistpaper}, we investigated the general twisting transformation relating two Roytenberg brackets:
\begin{equation}
    [u, v]_{\text{Roy}}' = \Psi^{-1} [\Psi u, \Psi v]_{\text{Roy}} \, .
    \label{twisttrick}
\end{equation}
Here, $\Psi: E \to E$ denotes a twist automorphism, while $E$ is the Drinfel'd double associated with a proto bialgebroid $(A, Z)$ and is endowed with the Roytenberg bracket
\begin{align}
    [U + \omega, V + \eta]_E = [U, V]_A + \tilde{\mathcal{L}}_{\omega} V + \tilde{\mathcal{K}}_{\eta} U + R(\omega, \eta) \oplus [\omega, \eta]_Z + \mathcal{L}_U \eta + \mathcal{K}_V \omega + H(U, V) \, ,
\end{align}
in the presence of the $H$- and $R$-twists. With respect to the decomposition $E = A \oplus Z$, the automorphism $\Psi$ admits the block representation
\begin{equation}
    \Psi = \begin{pmatrix}
                \psi_{11} & \psi_{12} \\
                \psi_{21} & \psi_{22}
            \end{pmatrix}\, ,
\label{psiform}
\end{equation}
where $\psi_{11} \in \text{End}(A)$, $\psi_{22} \in \text{End}(Z)$, $\psi_{12}: Z \to A$ and $\psi_{21}: A \to Z$. 

For the case most relevant to our discussion, particularly for the $SL(5)$ construction \cite{sofya}, one takes the initial bracket to be the Dorfman bracket
\begin{align}
    [U + \omega, V + \eta]_{\text{Dorf}} = [U, V]_A  \oplus \mathcal{L}_U \eta + \mathcal{K}_V \omega = [U, V]_A  \oplus \mathcal{L}_U \eta - \mathcal{L}_V \omega + d \iota_V \omega \, .
\label{dorfmanbracket}
\end{align}
The twist automorphism is furthermore chosen to be of the form
\begin{equation}
    \Psi_\Pi = \begin{pmatrix}
        1  & \Pi \\
        0 & 1
        \end{pmatrix} \, , \qquad \qquad \qquad \Psi_{\Pi}^{-1} = \begin{pmatrix}
        1  & - \Pi \\
        0 & 1
        \end{pmatrix} \, .
\label{psipi}
\end{equation}
Under this transformation, the anchor becomes $\rho_A \oplus \rho_A \Pi$. While the bracket on $A$ and the calculus elements remain unchanged, the twist generates the following tilde-calculus elements:
\begin{align}
    \tilde{\mathcal{L}}_\omega V &= [\Pi \omega, V]_A - \Pi \mathcal{K}_V \omega = [\Pi \omega, V]_A + \Pi \mathcal{L}_V \omega - \Pi d \iota_V \omega \, , \nonumber\\ 
    \tilde{\mathcal{K}}_\eta U &= [U, \Pi \eta]_A - \Pi \mathcal{L}_U \eta \, , \nonumber\\
    \tilde{d} &= - \Pi d \, , \nonumber\\
    \tilde{\iota}_{\eta} U &= \iota_U \eta \, .
\label{tildecalculuspi}
\end{align}
In addition, the twisting procedure equips $Z$ with the Koszul bracket
\begin{equation}
    [\omega, \eta]_Z = [\omega, \eta]_{\text{Kos}} := \mathcal{L}_{\Pi \omega} \eta + \mathcal{K}_{\Pi \eta} \omega = \mathcal{L}_{\Pi \omega} \eta - \mathcal{L}_{\Pi \eta} \omega + d \iota_{\Pi \eta} \omega \, .
\label{koszulbracket}
\end{equation}
The Koszul bracket satisfies the Jacobi identity whenever $\Pi[\omega, \eta]_Z - [\Pi \omega, \Pi \eta]_A = 0$. This condition is equivalently characterized by the vanishing of the $R$-twist generated by the twisting procedure. On the other hand, no $H$-twist is produced, as a consequence of the particular forms of both the initial bracket and the chosen twist. It follows that, in this situation, $Z$ acquires the structure of a metric-Bourbaki algebroid. The relation $\Pi[\omega, \eta]_Z - [\Pi \omega, \Pi \eta]_A = 0$ may be interpreted as a generalization of the requirement that $\Pi$ defines a Poisson or Nambu-Poisson structure on $A$. In the particular case $A = TM$, this condition is indeed equivalent to the Nambu-Poisson condition. All compatibility conditions are fulfilled when $\Pi[\omega, \eta]_Z - [\Pi \omega, \Pi \eta]_A = 0$ and $A$ carries a Lie algebroid structure, so that $g_A = 0$, with the calculus elements satisfying the standard Cartan calculus identities, such as the Cartan magic formula, $d^2 = 0$, and the remaining associated relations \cite{sofya}.

\section{$E_{6(6)}$ EDA as a Bialgebroid}

When the dimension of the Lie group $M$ is greater than four, differential forms of higher degree begin to contribute for the relevant vector bundles \cite{hull2007generalised}. In particular, for the 6-dimensional case, the relevant symmetry group is $E_{6(6)}$ and the vector bundle takes the form \cite{pacheco2008m, arvanitakis2018brane}
\begin{equation}
    E = TM \oplus \Lambda^2 T^*M \oplus \Lambda^5 T^*M \, ,
\label{fiveformbundle}
\end{equation}
which is endowed with the exceptional Courant bracket written in terms of the standard Cartan calculus operators as
\begin{equation}
    \bigl[U + \omega_2 + \omega_5,\; V + \eta_2 + \eta_5 \bigr]_{\text{ExcC}} 
    = [U,V]_{\mathrm{Lie}} 
    \oplus \left( \mathcal{L}_U \eta_2 - \iota_V d\omega_2 \right) 
    \oplus \left( \mathcal{L}_U \eta_5 - \iota_V d\omega_5 - \eta_2 \wedge d\omega_2 \right) ,
\label{exceptionalcourantbracket}
\end{equation}
where the degrees of the forms are displayed explicitly for convenience.

As we already observed in \cite{drinfeldpaper}, decomposing the bundle $E$ in \eqref{fiveformbundle} as $E = A \oplus Z$, we choose
\begin{equation}
A = TM \, , 
\qquad \qquad \qquad 
Z = \Lambda^2 T^*M \oplus \Lambda^5 T^*M \, ,
\end{equation}
together with
\begin{equation}
\mathcal{Z} = \Lambda^1 T^*M \oplus \Lambda^4 T^*M \, ,
\qquad \qquad \qquad
\mathbb{Z} = \Lambda^4 T^*M \, .
\end{equation}
With these identifications, the corresponding elements are given by
\begin{align}
    [U,V]_A &= [U,V]_{\mathrm{Lie}} \,, \nonumber\\
    \mathcal{L}_U(\eta_2 + \eta_5) &= \mathcal{L}_U \eta_2 + \mathcal{L}_U \eta_5 \,, \nonumber\\
    \mathcal{K}_V(\omega_2 + \omega_5) &= - \iota_V d\omega_2 - \iota_V d\omega_5 \,, \nonumber\\
    \iota_V(\omega_2 + \omega_5) &= \iota_V \omega_2 + \iota_V \omega_5 \,, \nonumber\\
    d(\xi_1 + \xi_4) &= d\xi_1 + d\xi_4 \,, \nonumber\\
    [\omega_2 + \omega_5, \eta_2 + \eta_5]_Z &= - \eta_2 \wedge d\omega_2 \,, \nonumber\\
    g_Z(\omega_2 + \omega_5, \eta_2 + \eta_5) &= - \eta_2 \wedge \omega_2 \,, \nonumber\\
    \mathbb{D}_Z \xi_4 &= d\xi_4 \, ,
\end{align}
where the others are zero including the $H$- and $R$-twists. All operators appearing on the right-hand side are the standard ones from the Cartan calculus.

In this decomposition, the metric $g_Z$ is chosen with a minus sign so that the metric invariance property can be established using the graded distributivity of the exterior derivative over the wedge product. Since no tilde-calculus operators appear in this bracket, we set $\tilde{\mathcal{L}}, \tilde{\mathcal{K}}, \tilde{\iota}$ and $\tilde{d}$ equal to zero, which renders $\mathcal{A}$ irrelevant. Moreover, because the bracket $[\cdot,\cdot]_A$ has no symmetric component, we take $g_A = 0$, so that $\mathbb{A}$ remains arbitrary. Since $H$ and $R$ are also zero, $g_H = g_R = 0$, and $\mathscr{A}$ and $\mathscr{Z}$ are arbitrary.

As $A$ is a Lie algebroid and the calculus elements consist solely of combinations of the usual Cartan calculus operations acting on forms of various degrees, all the calculus conditions \eqref{calculusconditionstwisted} are automatically satisfied. Likewise, each of the six Jacobi compatibility conditions \eqref{comp1twist}, \eqref{comp2twist}, \eqref{comp3twist}, and their duals can be verified directly. The metric invariance property is also satisfied with the metric
\begin{equation}
    g_E(U + \omega_2 + \omega_5, V + \eta_2 + \eta_5) = \iota_U \eta_2 + \iota_V \omega_2 \oplus \iota_U \eta_5 + \iota_V \omega_5 - \eta_2 \wedge \omega_2 \, ,
\end{equation}
and the first-order differential operator
\begin{equation}
    \mathbb{L}^E_{U + \omega_2 + \omega_5}(\xi_1 + \xi_4)
    = \mathcal{L}_U \xi_1 
    \oplus \mathcal{L}_U \xi_4 
    + d\omega_2 \wedge \xi_1 ,
\label{asdasd}
\end{equation}
since $Z$ satisfies metric invariance with $\mathbb{L}^Z = 0$, and all the compatibility conditions for metric invariance, namely \eqref{metricinvcond1twist}, \eqref{metricinvcond2twist}, and their duals are fulfilled. Hence, the exceptional Courant bracket induces an exceptional Drinfel'd algebroid via a metric-Bourbaki bialgebroid structure where the tilde-calculus vanishes and the twists are absent, and the twist automorphism is the identity. 

As a remark, we note a difference in the vector bundle on which the metric on $E = A \oplus Z$ takes values. Our metric $g_E$ takes values in $\mathbb{E} = T^*M \oplus \Lambda^4 T^*M$, whereas their metric in \cite{malek2021e6} takes values in $N = T^*M \oplus \Lambda^4 T^*M \oplus \left( T^*M \otimes \Lambda^6 T^*M \right)$ and the metric invariance condition is given by the metric
\begin{equation}
    \langle U + \omega_2 + \omega_ 5, V + \eta_2 + \eta_5 \rangle = \iota_U \eta_2 + \iota_V \omega_2 \oplus \iota_U \eta_5 - \omega_2 \wedge \eta_2 + \iota_V \omega_5 \oplus j \omega_2 \wedge \eta_5 + j \eta_2 \wedge \omega_5 \, ,
\end{equation}
and the first-order differential operator
\begin{equation}
    \mathbb{L}^E_{U + \omega_2 + \omega_5} \left( \xi_1 + \xi_4 + \xi_{1, 6} \right) = \mathcal{L}_U \xi_1 \oplus \mathcal{L}_U \xi_4 - \xi_1 \wedge d \omega_2 \oplus \mathcal{L}_U \xi_{1, 6} + j \xi_4 \wedge d \omega_2 + j \xi_1 \wedge d \omega_5 \, ,
\end{equation}
where the elements on the right-hand side are the usual Cartan calculus elements \cite{malek2021e6}. Here $j: \Lambda^k T^*M \otimes \Lambda^{7 - k} T^*M \to T^*M \otimes \Lambda^6 T^*M$ with $(j \omega \wedge \eta)(U) := \iota_U \omega \wedge \eta$ where we consider an element of $T^*M \otimes \Lambda^6 T^*M$ as a map of the form $TM \to \Lambda^6 T^*M$. This metric and first-order differential operator are identical to ours upon omitting the third component.

Next, we discuss the construction of $E_{6(6)}$ exceptional Drinfel'd algebroids following steps similar to \cite{sofya} guided by the algebra counterpart \cite{malek2021e6}. The twist automorphism applied to the exceptional Courant bracket \eqref{exceptionalcourantbracket} as the initial bracket is given by
\begin{equation}
    \Psi_\Pi = \begin{pmatrix}
        1  & \Pi_3 & \Pi_6 + \Pi_3 \circledast \Pi_3 \\
        0 & 1 & \iota_{\Pi_3} \\
        0 & 0 & 1
        \end{pmatrix} \, ,
\label{psipie66}
\end{equation}
which can be written in the block form for the decomposition $A = TM$ and $Z = \Lambda^2 T^*M \oplus \Lambda^5 T^*M$ as
\begin{equation}
    \Psi_{\Pi} = \begin{pmatrix}
        1 & \begin{pmatrix}\Pi_3 & \Pi_6+\Pi_3\circledast\Pi_3\end{pmatrix} \\
        0 & \begin{pmatrix}1 & \iota_{\Pi_3}\\0 & 1\end{pmatrix}
    \end{pmatrix} \, ,\qquad
    \Psi_{\Pi}^{-1} = \begin{pmatrix}
        1 & \begin{pmatrix}-\Pi_3 & -\Pi_6+\Pi_3\circledast\Pi_3\end{pmatrix}\\
        0 & \begin{pmatrix}1 & -\iota_{\Pi_3}\\0 & 1\end{pmatrix}
    \end{pmatrix} \, ,
\end{equation}
where $\Pi: Z = \Lambda^2 T^*M \oplus \Lambda^5 T^*M \to A = TM$ is a map of the block form
\begin{equation}
    \Pi = \begin{pmatrix}
        \Pi_3 \, ,  & \Pi_6 + \Pi_3 \circledast \Pi_3
    \end{pmatrix} \, .
\label{e6pimap}
\end{equation}
Thus the twist is a generalization of a $\beta$-transformation with a mixing of the two form degrees. Here, we use $\Pi_3 \circledast \Pi_3$ as a shorthand notation for
\begin{equation}
    (\Pi_3 \circledast \Pi_3)(e^{a_1}, e^{a_2}, e^{a_3}, e^{a_4}, e^{a_5}, e^c) = 5 \Pi^{[a_1 a_2 a_3} \Pi^{a_4 a_5] c} \, ,
\end{equation}
to match the second term in the last equation of \eqref{genframes} on a frame $(e_a)$.
The operation $\circledast$ can be defined in a frame independent manner as the bundle map
\begin{equation}
\Pi_3 \circledast \Pi_3: \Lambda^5 T^*M \longrightarrow TM \, ,
\qquad (\Pi_3 \circledast \Pi_3)(\omega_5) :=\frac{1}{2} \Pi_3 \bigl( \iota_{\Pi_3} \omega_5 \bigr) \, ,
\end{equation}
where $\iota_{\Pi_3}: \Lambda^5 T^*M \rightarrow \Lambda^2 T^*M$ denotes interior product by the trivector $\Pi_3$. More generally, for a $p$-vector $P \in \Lambda^p TM$, the interior product $\iota_P: \Lambda^q T^*M \rightarrow \Lambda^{q - p} T^*M$ is defined on decomposable multivectors by $\iota_{X_1 \wedge \cdots \wedge X_p} := \iota_{X_p} \cdots \iota_{X_1}$ and extended $C^\infty(M)$-linearly to arbitrary multivectors. Here, the second occurrence of $\Pi_3$ is understood as the naturally induced map $\Lambda^2T^*M\rightarrow TM$, so $\Pi_3 \circledast \Pi_3$ is a $TM$-valued pentavector instead of a hexavector. 

Owing to the block form above, the twist procedure generalizes that of the $SL(5)$ case \cite{sofya}. On a frame $(e_A) = \left( e_a, e^{a_1 a_2}, e^{a_1 a_2 a_3 a_4 a_5} \right)$, the generalized frame fields $E_A := \Psi_{\Pi} e_A$ explicitly read as in Equation (3.9) of \cite{malek2021e6}
\begin{align} E_a & = e_a \, , \nonumber\\
E^{a_1 a_2}& =-\lambda^{a_1 a_2 b} e_b + r^{a_1} \wedge r^{a_2} \, , \nonumber\\ 
E^{a_1 \ldots a_5} & =\left(\lambda^{a_1 \ldots a_5 b} + 5 \lambda^{\left[a_1 a_2 a_3 \right.} \lambda^{\left. a_4 a_5 \right] b}\right) e_b - 10 \lambda^{\left[ a_1 a_2 a_3 \right.} r^{a_4} \wedge r^{\left. a_5 \right]}+r^{a_1} \wedge \ldots \wedge r^{a_5} \, ,
\label{genframes}
\end{align}
where $(r^a)$ is the coframe dual to $(e_a)$ and $e^{a_1\ldots a_p}=r^{a_1}\wedge\cdots\wedge r^{a_p}$, $\lambda^{a b c}=-\Pi^{abc}$ and $\lambda^{a b c d ef}=\Pi^{abcdef}$ are the components in the conventions of \cite{malek2021e6}. The ``generalized Lie derivatives'' in \cite{malek2021e6} satisfy 
\begin{equation}
    \mathfrak{L}_{E_A} E_B^{\ M} = - X_{A B}{}^C E_C^{\ M} \, ,
\label{genlie}
\end{equation}
which is equivalent to 
\begin{equation}
    [E_A, E_B]_{\text{ExcC}} = - X_{A B}{}^C E_C \, ,
\label{asdasdasd}
\end{equation}
and hence 
\begin{equation}
    \Psi_{\Pi}^{-1} [\Psi_{\Pi} e_A, \Psi_{\Pi} e_B]_{\text{ExcC}} = [e_A, e_B]_{\text{Roy}}\, ,
\end{equation}
like in Equation \eqref{twisttrick}, where the full Roytenberg is of the form \eqref{twistedfullbracket} constructed from the twist procedure. The twist procedure induces the tilde-calculus elements in the form of Equation \eqref{tildecalculuspi}, with the transformed calculus elements; but of course the action of $\Pi$ should be thought as $\Pi = \begin{pmatrix} \Pi_3 \, ,  & \Pi_6 + \Pi_3 \circledast \Pi_3 \end{pmatrix}$ acting on the direct sum of 2- and 5-forms. In addition to the mixing of form degrees, the initial bracket, the exceptional Courant bracket, as opposed to the Dorfman bracket has the term
\begin{equation}
    [\omega_2 + \omega_5, \eta_2 + \eta_5]_Z = - \eta_2 \wedge d \omega_2 \, ,
\end{equation}
as a bracket on $Z = \Lambda^2 T^*M \oplus \Lambda^5 T^*M$, which results in some modifications. Note that this term is actually of the form $\Lambda^2 T^*M \times \Lambda^2 T^*M \to \Lambda^5 T^*M$, which is reflected on the existence of 5-index generators in the commutation relation of 2-index generators, which we present below. Due to the form of $\Psi_{\Pi}$, it does not alter $[\cdot,\cdot]_A$, and no $H$-twist is induced. The transformed calculus elements are
\begin{align}
    \mathcal L^{\prime}_U\eta &= \bigl(\mathcal L_U\eta_2 +\mathcal L_U\iota_{\Pi_3}\eta_5-\iota_{\Pi_3}\mathcal L_U\eta_5\bigr)\oplus\mathcal L_U\eta_5\, ,\nonumber\\
    \mathcal K^{\prime}_V\omega &= \bigl(-\iota_V d\omega_2 -\iota_V d\iota_{\Pi_3}\omega_5+\iota_{\Pi_3}\iota_V d\omega_5\bigr)\oplus -\iota_V d\omega_5\, ,\nonumber\\
    \iota^{\prime}_V\omega &= \iota_V(\omega_2+\iota_{\Pi_3}\omega_5)\oplus\iota_V\omega_5\, ,\qquad
    d^{\prime}(\xi_1+\xi_4)=(d\xi_1-\iota_{\Pi_3}d\xi_4)\oplus d\xi_4\, .
\end{align}
The corresponding tilde-calculus elements read
\begin{align}
    \tilde{\mathcal L}^{\prime}_\omega V &= [\Pi\omega,V]_A+\Pi_3\iota_V d(\omega_2+\iota_{\Pi_3}\omega_5)+(\Pi_6-\Pi_3\circledast\Pi_3)\iota_V d\omega_5\, ,\nonumber\\
    \tilde{\mathcal K}^{\prime}_\eta U &= [U,\Pi\eta]_A-\Pi_3\mathcal L_U(\eta_2+\iota_{\Pi_3}\eta_5)-(\Pi_6-\Pi_3\circledast\Pi_3)\mathcal L_U\eta_5\, ,\nonumber\\
    \tilde d^{\prime}(\xi_1+\xi_4) &= -\Pi_3 d\xi_1-(\Pi_6-\Pi_3\circledast\Pi_3)d\xi_4\, ,\qquad
    \tilde\iota^{\prime}_\eta U=\iota_U(\eta_2+\iota_{\Pi_3}\eta_5)\oplus\iota_U\eta_5\, .
\end{align}
Moreover, the bracket on $Z$ and the $R$-twist read :
\begin{align}
    [\omega, \eta]'_Z &= [\omega, \eta]^{\prime}_{\text{Kos}}-\bigl(-\iota_{\Pi_3}\oplus 1\bigr)\bigl((\eta_2+\iota_{\Pi_3}\eta_5)\wedge d(\omega_2+\iota_{\Pi_3}\omega_5)\bigr) \, , \nonumber\\
    R'(\omega, \eta) &= [\Pi \omega, \Pi \eta]_{\text{Lie}} - \Pi[\omega, \eta]'_Z \, , \nonumber\\
    \mathbb{D}'_Z (\xi_1 + \xi_4) &= (d \xi_1 -\iota_{\Pi_3}d\xi_4)\oplus d \xi_4 \, , \nonumber\\
    g'_Z(\omega_2 + \omega_5, \eta_2 + \eta_5) &= \iota_{\Pi\eta}\omega_2+\iota_{\Pi\omega}\eta_2+\iota_{\Pi\eta}\iota_{\Pi_3}\omega_5+\iota_{\Pi\omega}\iota_{\Pi_3}\eta_5\nonumber\\
      &\quad\oplus \iota_{\Pi\eta}\omega_5+\iota_{\Pi\omega}\eta_5-(\omega_2+\iota_{\Pi_3}\omega_5)\wedge(\eta_2+\iota_{\Pi_3}\eta_5)\, , 
\end{align}
where the Koszul bracket is defined by \eqref{koszulbracket} with the direct sum action of $\Pi$ and the transformed calculus $(\mathcal L^{\prime},\mathcal K^{\prime})$. Here the transformed contractions and $g'_Z$ take values in $T^*M\oplus\Lambda^4T^*M$. We impose the following bracket-morphism condition on $\Pi$, which is equivalent to $R'=0$:
\begin{align}
    &\Pi[\omega, \eta]'_Z - [\Pi \omega, \Pi \eta]_{\text{Lie}} \nonumber\\
    &= - (\Pi_6-\Pi_3\circledast\Pi_3)\bigl((\eta_2+\iota_{\Pi_3}\eta_5)\wedge d(\omega_2+\iota_{\Pi_3}\omega_5)\bigr) \nonumber\\
    &\quad +\Pi [\omega,\eta]^{\prime}_{\text{Kos}} - [\Pi\omega,\Pi\eta]_{\text{Lie}} \nonumber\\
    &= - (\Pi_6-\Pi_3\circledast\Pi_3) (\eta_2 \wedge d \omega_2) + \Pi_3 \mathcal{L}_{\Pi_3 \omega_2 + (\Pi_6 + \Pi_3 \circledast \Pi_3) \omega_5} \eta_2 \nonumber\\
    &\quad + (\Pi_6-\Pi_3\circledast\Pi_3) \mathcal{L}_{\Pi_3 \omega_2 + (\Pi_6 + \Pi_3 \circledast \Pi_3) \omega_5} \eta_5 \nonumber\\
    &\quad - \Pi_3 \mathcal{L}_{\Pi_3 \eta_2 + (\Pi_6 + \Pi_3 \circledast \Pi_3) \eta_5} \omega_2 - (\Pi_6-\Pi_3\circledast\Pi_3) \mathcal{L}_{\Pi_3 \eta_2 + (\Pi_6 + \Pi_3 \circledast \Pi_3) \eta_5} \omega_5 \nonumber\\
    &\quad + \Pi_3 d \iota_{\Pi_3 \eta_2 + (\Pi_6 + \Pi_3 \circledast \Pi_3) \eta_5} \omega_2 + (\Pi_6-\Pi_3\circledast\Pi_3) d \iota_{\Pi_3 \eta_2 + (\Pi_6 + \Pi_3 \circledast \Pi_3) \eta_5} \omega_5 \nonumber\\
    &\quad +\Pi_3\mathcal L_{\Pi\omega}\iota_{\Pi_3}\eta_5-\Pi_3\iota_{\Pi\eta}d\iota_{\Pi_3}\omega_5\nonumber\\
    &\quad -(\Pi_6-\Pi_3\circledast\Pi_3)(\eta_2\wedge d\iota_{\Pi_3}\omega_5+(\iota_{\Pi_3}\eta_5)\wedge d\omega_2)\nonumber\\
    &\quad -(\Pi_6-\Pi_3\circledast\Pi_3)((\iota_{\Pi_3}\eta_5)\wedge d\iota_{\Pi_3}\omega_5)\nonumber\\
    &\quad - [\Pi_3 \omega_2 + (\Pi_6 + \Pi_3 \circledast \Pi_3) \omega_5, \Pi_3 \eta_2 + (\Pi_6 + \Pi_3 \circledast \Pi_3) \eta_5]_{\text{Lie}} \nonumber\\ 
    &= 0 \, ,
\label{generalizednpcondition}
\end{align}
which is quite lengthy in its open form, but it is nevertheless analogous to Nambu-Poisson condition in some sense. Focusing on different components of $Z = \Lambda^2 T^*M \oplus \Lambda^5 T^*M$, we observe:
\begin{align}
    0 &= - (\Pi_6-\Pi_3\circledast\Pi_3)(\eta_2\wedge d\omega_2)+\Pi_3\mathcal L_{\Pi_3\omega_2}\eta_2-\Pi_3\mathcal L_{\Pi_3\eta_2}\omega_2+\Pi_3d\iota_{\Pi_3\eta_2}\omega_2-[\Pi_3\omega_2,\Pi_3\eta_2]_{\text{Lie}}\, ,\nonumber\displaybreak[0]\\
    0 &= (\Pi_6-\Pi_3\circledast\Pi_3)\mathcal L_{\Pi_3\omega_2}\eta_5-\Pi_3\mathcal L_{(\Pi_6+\Pi_3\circledast\Pi_3)\eta_5}\omega_2+\Pi_3d\iota_{(\Pi_6+\Pi_3\circledast\Pi_3)\eta_5}\omega_2\nonumber\\
      &\quad +\Pi_3\mathcal L_{\Pi_3\omega_2}\iota_{\Pi_3}\eta_5-(\Pi_6-\Pi_3\circledast\Pi_3)((\iota_{\Pi_3}\eta_5)\wedge d\omega_2)-[\Pi_3\omega_2,(\Pi_6+\Pi_3\circledast\Pi_3)\eta_5]_{\text{Lie}}\, ,\nonumber\displaybreak[0]\\
    0 &= \Pi_3\mathcal L_{(\Pi_6+\Pi_3\circledast\Pi_3)\omega_5}\eta_2-(\Pi_6-\Pi_3\circledast\Pi_3)\mathcal L_{\Pi_3\eta_2}\omega_5+(\Pi_6-\Pi_3\circledast\Pi_3)d\iota_{\Pi_3\eta_2}\omega_5\nonumber\\
      &\quad -\Pi_3\iota_{\Pi_3\eta_2}d\iota_{\Pi_3}\omega_5-(\Pi_6-\Pi_3\circledast\Pi_3)(\eta_2\wedge d\iota_{\Pi_3}\omega_5)-[(\Pi_6+\Pi_3\circledast\Pi_3)\omega_5,\Pi_3\eta_2]_{\text{Lie}}\, ,\nonumber\displaybreak[0]\\
    0 &= (\Pi_6-\Pi_3\circledast\Pi_3)\mathcal L_{(\Pi_6+\Pi_3\circledast\Pi_3)\omega_5}\eta_5-(\Pi_6-\Pi_3\circledast\Pi_3)\mathcal L_{(\Pi_6+\Pi_3\circledast\Pi_3)\eta_5}\omega_5\nonumber\\
      &\quad + (\Pi_6-\Pi_3\circledast\Pi_3)d\iota_{(\Pi_6+\Pi_3\circledast\Pi_3)\eta_5}\omega_5\nonumber\\
      &\quad +\Pi_3\mathcal L_{\Pi\omega_5}\iota_{\Pi_3}\eta_5-\Pi_3\iota_{\Pi\eta_5}d\iota_{\Pi_3}\omega_5\nonumber\\
      &\quad -(\Pi_6-\Pi_3\circledast\Pi_3)((\iota_{\Pi_3}\eta_5)\wedge d\iota_{\Pi_3}\omega_5)-[(\Pi_6+\Pi_3\circledast\Pi_3)\omega_5,(\Pi_6+\Pi_3\circledast\Pi_3)\eta_5]_{\text{Lie}}\, .
\end{align}
Note that the last one, even though it is the longest one, can be written in the form 
\begin{equation}
    (\Pi_3,\Pi_6+\Pi_3\circledast\Pi_3)[\omega_5, \eta_5]^{\prime}_{Z} - [(\Pi_6 + \Pi_3 \circledast \Pi_3) \omega_5, (\Pi_6 + \Pi_3 \circledast \Pi_3) \eta_5]_{\text{Lie}} = 0 \, ,
\end{equation}
Here, the transformed bracket may have both 2-form and 5-form components. This still resembles the bracket-morphism condition of a Nambu-Poisson structure. On the other hand, the first condition similarly reads
\begin{equation}
    \Pi_3 [\omega_2, \eta_2]_{\text{Kos}} - [\Pi_3 \omega_2, \Pi_3 \eta_2]_{\text{Lie}} = (\Pi_6-\Pi_3\circledast\Pi_3)(\eta_2 \wedge d \omega_2) \, ,
\end{equation}
where the Koszul bracket now is constructed with $\Pi_3$. This is best described as a deformation of the usual Nambu-Poisson bracket-morphism condition by $\Pi_3$ and $\Pi_6$. Twisted-Poisson structures can be defined \cite{vsevera2001poisson}, whereas the natural extension of this to Nambu-Poisson case does not work \cite{jurvco2013p}. Yet, above results indicate that certain other twists of Nambu-Poisson structures are relevant for physical motivations, so we plan to investigate them elsewhere in the future. The second and third conditions describe the mixed compatibility between the trivector $\Pi_3$ and the higher multivector $\Pi_6 + \Pi_3 \circledast \Pi_3$. Unlike the first and fourth conditions, which can be interpreted as generalized Nambu-Poisson-type conditions for inputs of the same degree, these two conditions couple the $\Lambda^2 T^*M$ and $\Lambda^5 T^*M$ sectors. Therefore, $\Pi_3$ and $\Pi_6 + \Pi_3 \circledast \Pi_3$ should not, in general, be regarded as defining two independent Nambu-Poisson-type structures. Rather, the four conditions above collectively describe a coupled generalized Nambu structure, in which the lower- and higher-degree multivector components are subject to nontrivial mutual compatibility conditions.

The linearity, calculus and compatibility conditions regarding the algebroid axioms can be explicitly checked. Under the condition \eqref{generalizednpcondition}, the calculus and Jacobi identities follow from the transformed bracket and symmetric part. Hence, we focus on the conditions which include $[\cdot,\cdot]'_Z$, $\mathbb{D}'_Z$ and $g'_Z$ terms, together with the corresponding metric compatibility conditions:
\begin{align}
    \tilde{\mathcal{L}}^{\prime}_{\omega} \tilde{\mathcal{L}}^{\prime}_{\eta} W - \tilde{\mathcal{L}}^{\prime}_{\eta} \tilde{\mathcal{L}}^{\prime}_{\omega} W - \tilde{\mathcal{L}}^{\prime}_{[{\omega}, {\eta}]'_Z} W &= 0 \, , \nonumber\\
    \tilde{\mathcal{L}}^{\prime}_{\omega} \tilde{d}^{\prime} \tilde{\iota}^{\prime}_{\mu} V - \tilde{d}^{\prime} \tilde{\iota}^{\prime}_{[{\omega}, {\mu}]'_Z} V - \tilde{d}^{\prime} \tilde{\iota}^{\prime}_{\mu} \tilde{\mathcal{L}}^{\prime}_{\omega} V &= 0 \, , \nonumber\\
    \mathcal{D}^{Z'}_{\mathcal{L}^{\prime}_U}(\eta, \mu) &= \mathcal{L}^{\prime}_{\tilde{\mathcal{K}}^{\prime}_{\eta} U} \mu + \mathcal{K}^{\prime}_{\tilde{\mathcal{K}}^{\prime}_{\mu} U} \eta \, , \nonumber \\
    \mathcal{L}^{\prime}_{\tilde{d}^{\prime} \tilde{\iota}^{\prime}_{\eta} U} \mu &= - [d^{\prime} \iota^{\prime}_U \eta, \mu]'_Z \, , \nonumber \\
    d^{\prime} \iota^{\prime}_{\tilde{\mathcal{L}}^{\prime}_{\omega} W} \eta - d^{\prime} \iota^{\prime}_{\tilde{d}^{\prime} \tilde{\iota}^{\prime}_{\eta} W} \omega + d^{\prime} \iota^{\prime}_W [\omega, \eta]'_Z &= \mathbb{D}'_Z g'_Z(d^{\prime} \iota^{\prime}_W \eta, \omega) - \mathbb{D}'_Z g'_Z(\mathcal{K}^{\prime}_W \omega, \eta) \, , \nonumber\\
    \tilde{\mathbb{L}}^{\prime}_\omega g'_Z(\eta, \mu) &= g'_Z([\omega, \eta]'_Z, \mu) + g'_Z(\eta, [\omega, \mu]'_Z) \, , \nonumber\\
    \mathbb{L}^{\prime}_U g'_Z(\eta, \mu)  &= 0 \oplus \tilde{\iota}^{\prime}_\mu \tilde{\mathcal{K}}^{\prime}_\eta U + \tilde{\iota}^{\prime}_\eta \tilde{\mathcal{K}}^{\prime}_\mu U \oplus g'_Z(\mathcal{L}^{\prime}_U \eta, \mu) + g'_Z(\eta, \mathcal{L}^{\prime}_U \mu) \oplus \iota^{\prime}_{\tilde{\mathcal{K}}^{\prime}_\eta U} \mu + \iota^{\prime}_{\tilde{\mathcal{K}}^{\prime}_\mu U} \eta \, , \nonumber\\
    \tilde{\mathbb{L}}^{\prime}_\omega (\tilde{\iota}^{\prime}_\mu V \oplus \iota^{\prime}_V \mu) &= 0 \oplus \tilde{\iota}^{\prime}_\mu \tilde{\mathcal{L}}^{\prime}_\omega V + \tilde{\iota}^{\prime}_{[\omega, \mu]'_Z} V \oplus g'_Z(\mathcal{K}^{\prime}_V \omega, \mu) \oplus \iota^{\prime}_{\tilde{\mathcal{L}}^{\prime}_\omega V} \mu + \iota^{\prime}_V [\omega, \mu]'_Z \, .
\end{align}
Condition \eqref{generalizednpcondition} ensures that $\Pi$ intertwines the transformed bracket on $Z$ with the Lie bracket on~$TM$. Using this bracket-morphism property together with the standard Cartan calculus identities, $d^2=0$, and the graded Leibniz rule for the exterior derivative, one can verify the compatibility relations involving the transformed calculus. The remaining relations involving $\mathbb{L}$ and $\widetilde{\mathbb{L}}$ express the corresponding compatibility with the vector-valued metric structures since they read $\mathbb{L}^{\prime}_U (\xi_1 + \xi_4) = \mathcal{L}_U \xi_1 + \mathcal{L}_U \xi_4$ and $\widetilde{\mathbb{L}}^{\prime}_{\omega} (\xi_1 + \xi_4) = \mathcal{L}_{\Pi \omega} \xi_1 \oplus \left( \mathcal{L}_{\Pi \omega} \xi_4 + d(\omega_2+\iota_{\Pi_3}\omega_5) \wedge \xi_1 \right)$. Therefore, the generalized Nambu-Poisson-type conditions, together with the identities of the underlying Cartan calculus, provide the conditions required for the transformed structure to define a metric-Bourbaki bialgebroid. 

Now, we want to compare the algebroid version with the $E_{6(6)}$ exceptional Drinfel'd algebra in \cite{malek2021e6}. The general forms of structure functions (or non-constant fluxes) when they are not constant are not presented in \cite{malek2021e6}, yet just like $SL(5)$ case induced elements would reproduce these structure functions for $E_{6(6)}$ case since in the frame independent formalism they can be written exactly in the same form.  As we explain below, requiring certain algebraic and differential conditions, these structure functions become constant, and they coincide with the structure constants of the $E_{6(6)}$ exceptional Drinfel'd algebra which is defined via the commutation relations given in Equation (2.13) of \cite{malek2021e6}:
\begin{align}
T_a \circ T_b &= f_{ab}{}^{c}\, T_c \, , \nonumber \\
T_a \circ T^{b_1 b_2} &= f_{a}{}^{b_1 b_2 c}\, T_c + 2 f_{ac}{}^{[b_1} T^{b_2] c} \, , \nonumber \\
T_a \circ T^{b_1 \dots b_5} &= - f_{a}{}^{b_1 \dots b_5 c}\, T_c + 10 f_{a}{}^{[b_1 b_2 b_3} T^{b_4 b_5]} - 5 f_{ac}{}^{[b_1} T^{b_2 \dots b_5] c} \, , \nonumber\displaybreak[0] \\
T^{a_1 a_2} \circ T_b &= - f_{b}{}^{a_1 a_2 c}\, T_c + 3 f_{[c_1 c_2}{}^{[a_1} \delta_{b]}^{a_2]} T^{c_1 c_2} \, , \nonumber \\
T^{a_1 a_2} \circ T^{b_1 b_2} &= -2 f_{c}{}^{a_1 a_2 [b_1} T^{b_2] c} + f_{c_1 c_2}{}^{[a_1} T^{a_2] b_1 b_2 c_1 c_2} \, , \nonumber \\
T^{a_1 a_2} \circ T^{b_1 \dots b_5} &= 5 f_{c}{}^{a_1 a_2 [b_1} T^{b_2 \dots b_5] c} \, , \nonumber \\
T^{a_1 \dots a_5} \circ T_b &= f_{b}{}^{a_1 \dots a_5 c}\, T_c - 10 f_{b}{}^{[a_1 a_2 a_3} T^{a_4 a_5]} - 20 f_{c}{}^{[a_1 a_2 a_3} \delta_{b}^{a_4} T^{a_5] c} \, , \nonumber \\
&\quad + 5 f_{bc}{}^{[a_1} T^{a_2 \dots a_5] c} + 10 f_{c_1 c_2}{}^{[a_1} \delta_{b}^{a_2} T^{a_3 a_4 a_5] c_1 c_2} \, , \nonumber \\
T^{a_1 \dots a_5} \circ T^{b_1 b_2} &= 2 f_{c}{}^{a_1 \dots a_5 [b_1} T^{b_2] c} - 10 f_{c}{}^{[a_1 a_2 a_3} T^{a_4 a_5] b_1 b_2 c} \, , \nonumber \\
T^{a_1 \dots a_5} \circ T^{b_1 \dots b_5}  &= -5 f_{c}{}^{a_1 \dots a_5 [b_1} T^{b_2 \dots b_5] c} \, , 
\end{align}
subjected to the quadratic constraints
\begin{align}
0 &= 3 f_{[a_1 a_2}{}^{c} f_{a_3] c}{}^{b} \, , \nonumber \\
0 &= f_{a}{}^{d c_1 c_2} f_{d}{}^{b_1 b_2 b_3}
     - 3 f_{d}{}^{c_1 c_2 [b_1} f_{a}{}^{b_2 b_3] d}
     + f_{d_1 d_2}{}^{[c_1} f_{a}{}^{c_2]b_1 b_2 b_3 d_1 d_2}
     \, , \nonumber \\
0 &= f_{a}{}^{d c_1 \dots c_5} f_{d}{}^{b_1 \dots b_6}
     - 6 f_{d}{}^{c_1 \dots c_5 [b_1} f_{a}{}^{b_2 \dots b_6] d}
     \, , \nonumber \\
0 &= f_{a_1 a_2}{}^{c} f_{c}{}^{b_1 b_2 b_3}
     + 6 f_{c [a_1}{}^{[b_1} f_{a_2]}{}^{|c|b_2 b_3]}
     \, , \nonumber \\
0 &= f_{a_1 a_2}{}^{c} f_{c}{}^{b_1 \dots b_6}
     + 12 f_{c [a_1}{}^{[b_1} f_{a_2]}{}^{|c|b_2 \dots b_6]}
     - 20 f_{[a_1}{}^{[b_1 b_2 b_3} f_{a_2]}{}^{b_4 b_5 b_6]}
     \, , \nonumber \\
0 &= f_{d_1 d_2}{}^{a} f_{c}{}^{d_1 d_2 b} \, . 
\end{align}
Algebraic identities analogous to the ones in the $SL(5)$ case are not presented in the paper \cite{malek2021e6}, yet the condition which they would follow is given as the invariance condition 
\begin{equation}
    X_{A B}{ }^D\left(A_g\right)_D{ }^C=\left(A_g\right)_A{ }^D\left(A_g\right)_B{ }^E X_{D E}{ }^C \, .
\label{invariancecondition}
\end{equation}
This equation follows from the Jacobi identity for the constant-frame algebra.

On the other hand, the following differential conditions are presented which is equivalent to the existence of 3- and 6-brackets constructed in \cite{malek2021e6}:
\begin{align} 
    d \Pi^{a_1 a_2 a_3} & =r^b\left(-f_b{ }^{a_1 a_2 a_3}+3 f_{b c}{ }^{\left[a_1\right.} \Pi^{\left.|c| a_2 a_3\right]}\right) \, , \nonumber 
    \\ d \Pi^{a_1 \ldots a_6} & =r^b\left(f_b{ }^{a_1 \ldots a_6}+6 f_{b c}{ }^{\left[a_1\right.} \Pi^{\left.|c| a_2 \ldots a_6\right]}- 10 f_b{ }^{\left[a_1 a_2 a_3\right.} \Pi^{\left.a_4 a_5 a_6\right]}\right) \, , 
\label{differentialconditions}
\end{align}
where the coframe $(r^a)$ is right-invariant. In this sense, these brackets are related to the $(3, 6)$-Nambu-Lie group, where the 6-bracket satisfies the fundamental identity and the fundamental identity for the 3-bracket is modified by the 6-bracket and the invariant coproduct, which again hints some notion of a twist for Nambu-Poisson structures. For the six-dimensional group realization, \cite{malek2021e6} further argues that $f_b{}^{a_1\ldots a_6}=0$ and $\lambda^{a_1\ldots a_6}=0$. In the case of $SL(5)$ exceptional Drinfel'd algebra, one only has the first identity which follows from the multiplicativity of the Nambu-Poisson structure, which makes the base manifold $M$ a usual Nambu-Lie group. In the $E_{6(6)}$ case, one has a generalized notion of multiplicativity in the sense of Equation (2.11) of \cite{malek2021e6}. In the algebroid level, these would be related to Nambu-Lie groupoids \cite{das2020multiplicative}, and exceptional Drinfel'd rackoids \cite{drinfeldpaper, sofya}, which are out of scope of this paper. We note that the invariance identity following from the Jacobi identity for the full Roytenberg bracket is directly related to the rackoid distributive property $u \triangleright (v \triangleright w) = (u \triangleright v) \triangleright (u \triangleright w)$ associated with the integration of the metric-Bourbaki bialgebroid structure on the Drinfel'd double. 

Crucially, we observe that the differential conditions are equivalent to requiring the frame coefficients of the tilde-calculus element $\tilde{\mathcal{K}}^{\prime}$ to be constant when the frame $(e_a)$ is right-invariant, dual to $(r^a)$, so that the Lie bracket also induces constant structure functions on the base manifold $M$. Using the first identity in \eqref{differentialconditions}, we obtain
\begin{align}
(\tilde{\mathcal K}^{\prime}_{e^{a_1 a_2}} e_b)^{a_3}
&=
e_b \Pi^{a_1 a_2 a_3} - 3 f_{bc}{}^{[a_1} \Pi^{|c| a_2 a_3]} \, , \nonumber \\
(\tilde{\mathcal K}^{\prime}_{e^{a_1\ldots a_5}} e_b)^{a_6}
&=
e_b \Pi^{a_1 \ldots a_6} - 6 f_{bc}{}^{[a_1} \Pi^{|c| a_2 \ldots a_6]}
+ 10 f_b{}^{[a_1 a_2 a_3} \Pi^{a_4 a_5 a_6]} \, ,
\end{align}
since the differential identities can be written as
\begin{align}
-f_b{}^{a_1 a_2 a_3} &= e_b \Pi^{a_1 a_2 a_3} - 3 f_{bc}{}^{[a_1} \Pi^{|c| a_2 a_3]}
 \, , \nonumber \\
f_b{}^{a_1 \ldots a_6} &= e_b \Pi^{a_1 \ldots a_6}
- 6 f_{bc}{}^{[a_1} \Pi^{|c| a_2 \ldots a_6]}
+ 10 f_b{}^{[a_1 a_2 a_3} \Pi^{a_4 a_5 a_6]} \, ,
\end{align}
where the right-hand sides completely match. In \cite{malek2021e6}, these differential conditions \eqref{differentialconditions} and above adjoint invariance condition \eqref{invariancecondition} are used to prove that the generalized frame fields indeed form the $E_{6(6)}$ exceptional Drinfel'd algebra with constant structure functions with the exceptional Courant bracket. Under these frame conditions, the structure functions of the full Roytenberg bracket we have constructed coincide up to the convention $T_A\leftrightarrow -e_A$ with the structure constants of the $E_{6(6)}$ exceptional Drinfel'd algebra with correct commutation relations when evaluated on the untwisted frames. Moreover, the quadratic constraints follow either directly from the Jacobi conditions in Equation \eqref{jacobicondition} and the first Jacobi compatibility condition \eqref{comp1twist}, or from their respective duals, all of which have been established above. We also note that due to other compatibility conditions, the structure functions/constants also satisfy many other properties that we have presented in Section 2. Hence, we conclude that $E_{6(6)}$ exceptional Drinfel'd algebra is a metric-Bourbaki algebroid coming from the Drinfel'd double of a metric-Bourbaki bialgebroid constructed through a twist procedure by a Nambu-Poisson-like entity $\Pi = (\Pi_3, \Pi_6 + \Pi_3 \circledast \Pi_3)$. It is therefore an exceptional Drinfel'd algebroid in the sense that we have introduced in \cite{sofya}, and it can be also considered as a matched pair of Leibniz algebras or algebroids.

To sum up, the above discussion shows that the $E_{6(6)}$ exceptional Drinfel'd algebra admits a frame independent realization as an exceptional Drinfel'd algebroid within the general calculus and bialgebroid framework introduced in the preceding sections. More precisely, for the decomposition
\begin{equation}
A = TM \, ,
\qquad
Z = \Lambda^2 T^*M \oplus \Lambda^5 T^*M \, ,
\end{equation}
the full Roytenberg bracket arises as the Drinfel'd double bracket of a metric-Bourbaki bialgebroid. The transformed calculus and tilde-calculus provide the mutual actions between the two constituent algebroids, while the corresponding compatibility conditions ensure that their direct sum carries the required metric-Bourbaki algebroid structure. In this sense, the $E_{6(6)}$ exceptional Drinfel'd algebra can be regarded as the constant-frame realization of an exceptional Drinfel'd algebroid, extending the $SL(5)$ construction discussed in Section~3, where differential identities play a fundamental role in the constancy and the global structures.

Compared with the $SL(5)$ case, the $E_{6(6)}$ construction contains the additional $\Lambda^5T^*M$ sector and is governed by the coupled multivector data $\Pi_3$ and $\Pi_6$, leading to generalized Nambu-Poisson-type and mixed compatibility conditions. Moreover, the presence of the intrinsic coupling between the 2-form and 5-form sectors makes the relation with the general proto bialgebroid framework particularly significant. Although the decomposition considered in this section gives an untwisted metric-Bourbaki bialgebroid, alternative decompositions of the same exceptional tangent bundle do not, in general, preserve the closure of both summands under the bracket. As we show in the following section, these decompositions are naturally described as proto metric-Bourbaki bialgebroids with non-vanishing $H$- or $R$-twists. Thus, the $E_{6(6)}$ exceptional Drinfel'd algebroid provides a concrete realization in which the bialgebroid and proto bialgebroid structures developed in Section~2 arise from different decompositions of a single exceptional algebroid.

\section{$E_{6(6)}$ EDA as a Proto Bialgebroid in the Presence of Twists}

In the previous section, we considered the decomposition $A = TM$ and $Z = \Lambda^2 T^*M \oplus \Lambda^5 T^*M$ for which both summands are closed under the bracket and the resulting structure is described by a metric-Bourbaki bialgebroid. However, the exceptional tangent bundle
\begin{equation}
E = TM \oplus \Lambda^2 T^*M \oplus \Lambda^5 T^*M
\end{equation}
admits alternative decompositions into two constituent bundles. From the perspective of the general framework developed in Section 2, it is therefore natural to investigate how the corresponding bialgebroid or proto bialgebroid structure depends on the choice of decomposition. We do not count the exchange of $A$ and $Z$ as new decomposition as our formalism is completely analogous in these cases. As we will see, the distinction between the bialgebroid and proto bialgebroid descriptions is decomposition-dependent.

The essential difference originates from the term $- \eta_2 \wedge  d \omega_2$ in the exceptional Courant bracket. In the decomposition used in the previous section, this term is internal to the bracket on $Z=\Lambda^2 T^*M \oplus \Lambda^5 T^*M$. For the alternative decompositions, however, the same term takes values in the complementary summand and therefore measures a failure of closure. Consequently, it is naturally interpreted as an $H$- or $R$-twist, depending on the chosen decomposition. The corresponding structures are thus no longer ordinary metric-Bourbaki bialgebroids, but proto metric-Bourbaki bialgebroids. This demonstrates explicitly how different decompositions of the same exceptional algebroid can lead to distinct bialgebroid and proto bialgebroid realizations while reproduced by the same initial bracket as the exceptional Courant bracket.

In the decomposition $A = TM \oplus \Lambda^2 T^* M, Z = \Lambda^5 T^*M$, there is an $H$-twist of the form $H: A \times A \to Z$ given by
\begin{equation}
    H(U + \omega_2, V + \eta_2) = - \eta_2 \wedge d \omega_2 \, .
\end{equation}
On the other hand, the decomposition $A = TM \oplus \Lambda^5 T^*M, Z = \Lambda^2 T^*M$ yields the following $R$-twist:
\begin{equation}
    R(\omega_2, \eta_2) = 0 \oplus - \eta_2 \wedge d \omega_2 \, .
\end{equation}
Hence, for these decompositions we need to use the twisted version of the calculus formalism which we have analyzed in Section 2 following \cite{twistpaper}.

For the decomposition $A = TM \oplus \Lambda^2 T^*M$ and $Z = \Lambda^5 T^*M$, with $\mathbb{A}=\Lambda^{1}T^*M$ and $\mathcal{Z} = \mathscr{Z} = \Lambda^4 T^*M$, the elements are given by
\begin{align}
    [U + \omega_2, V + \eta_2]_A &= [U, V]_{\text{Lie}} \oplus \mathcal{L}_U \eta_2 - \iota_V d \omega_2 = [U + \omega_2, V + \eta_2]_{\text{Dorf}} \, , \nonumber\\
    g_A(U + \omega_2, V + \eta_2) &= \iota_U \eta_2 + \iota_V \omega_2 \, , \nonumber\\
    \mathbb{D}_A \xi_{1} &= d \xi_{1} \, , \nonumber\\
    \mathcal{L}_{U + \omega_2} \eta_5 &= \mathcal{L}_U \eta_5 \, , \nonumber\\
    \mathcal{K}_{V + \eta_2} \omega_5 &= - \iota_V d \omega_5 \, , \nonumber\\
    \iota_{V + \eta_2} \omega_5 &= \iota_V \omega_5 \, , \nonumber\\
    d \xi_4 &= d \xi_4 \, , \nonumber\\
    H(U + \omega_2, V + \eta_2) &= - \eta_2 \wedge d \omega_2 \, , \nonumber\\
    g_H(U + \omega_2, V + \eta_2) &= -\eta_2 \wedge \omega_2 \, , \nonumber\\
    d_H \xi_4 &= d \xi_4 \, ,
\end{align}
where all the others are zero, and the elements on the right-hand side are all usual Cartan calculus elements. Moreover, for the remaining decomposition $A = TM \oplus \Lambda^5 T^*M$ and $Z = \Lambda^2 T^*M$, with $\mathbb{A} = \mathscr{A} = \Lambda^4 T^*M$ and $\mathcal{Z} = T^*M$, they are given by
\begin{align}
    [U + \omega_5, V + \eta_5]_A &= [U, V]_{\text{Lie}} \oplus \mathcal{L}_U \eta_5 - \iota_V d \omega_5 = [U + \omega_5, V + \eta_5]_{\text{Dorf}} \, , \nonumber\\
    g_A(U + \omega_5, V + \eta_5) &= \iota_U \eta_5 + \iota_V \omega_5 \, , \nonumber\\
    \mathbb{D}_A \xi_4 &= d \xi_4 \, , \nonumber\\
    \mathcal{L}_{U + \omega_5} \eta_2 &= \mathcal{L}_U \eta_2 \, , \nonumber\\
    \mathcal{K}_{V + \eta_5} \omega_2 &= - \iota_V d \omega_2 \, , \nonumber\\
    \iota_{V + \eta_5} \omega_2 &= \iota_V \omega_2 \, , \nonumber\\
    d \xi_1 &= d \xi_1 \, , \nonumber\\
    R(\omega_2, \eta_2) &= 0\oplus - \eta_2 \wedge d \omega_2 \, , \nonumber\\
    g_R(\omega_2, \eta_2) &= -\eta_2 \wedge \omega_2 \, , \nonumber\\
    d_R \xi_4 &= 0\oplus d \xi_4 \, ,
\end{align}
where all the others are zero, and the elements on the right-hand side are all usual Cartan calculus operators. Note these two decompositions induce almost the same elements acting on different degree forms, but the twist is given by $H$ and $R$ terms. Since we proved for the first untwisted decomposition, all the compatibility conditions for these decompositions necessarily hold, which can be also checked separately. Hence these decompositions imply that the full bracket induces an exceptional Drinfel'd algebroid via a proto metric-Bourbaki bialgebroid structure. In the terminology of \cite{twistpaper}, $A = TM \oplus \Lambda^2 T^*M$ and $Z = \Lambda^5 T^*M$ decomposition is a quasi (metric-Bourbaki) bialgebroid, and $A = TM \oplus \Lambda^5 T^*M$ and $Z = \Lambda^2 T^*M$ decomposition is a tilde-quasi (metric-Bourbaki) bialgebroid. These are special cases of proto bialgebroids where $R = 0$ and $H = 0$, respectively, which extend the usual quasi Lie and Lie-quasi bilgebroids of \cite{roytenberg2002quasi}. Note that since both of these decompositions have $H$- or $R$-twists, they no longer constitute a matched pair structure. 

Now, we can start by twisting this initial data to construct the exceptional Drinfel'd algebroid. The twist matrix \eqref{psipie66} can be written in the block form for the decomposition $A = TM \oplus \Lambda^2 T^*M$ and $Z = \Lambda^5 T^*M$ as
\begin{align}
    \Psi_{\Pi} &= \begin{pmatrix}
       \begin{pmatrix}1&\Pi_3\\0&1\end{pmatrix} & \begin{pmatrix}\Pi_6+\Pi_3\circledast\Pi_3\\\iota_{\Pi_3}\end{pmatrix}\\
       0&1
    \end{pmatrix}
    =\begin{pmatrix}1&\begin{pmatrix}\Pi_6+\Pi_3\circledast\Pi_3\\\iota_{\Pi_3}\end{pmatrix}\\0&1\end{pmatrix}\begin{pmatrix}m&0\\0&1\end{pmatrix}\, ,\nonumber\\
    \Psi_{\Pi}^{-1} &= \begin{pmatrix}
      \begin{pmatrix}1&-\Pi_3\\0&1\end{pmatrix} & \begin{pmatrix}-\Pi_6+\Pi_3\circledast\Pi_3\\-\iota_{\Pi_3}\end{pmatrix}\\
      0&1
    \end{pmatrix}\, ,
\end{align}
where $m: A = TM \oplus \Lambda^2 T^*M \to A = TM \oplus \Lambda^2 T^*M$ is a map of the block form
\begin{equation}
    m = \begin{pmatrix}
        1 & \Pi_3 \\
        0 & 1
    \end{pmatrix} \, , \qquad \qquad \qquad m^{-1} = \begin{pmatrix}
        1 & - \Pi_3 \\
        0 & 1
    \end{pmatrix} \, ,
\end{equation}
and $(\Pi_6 + \Pi_3\circledast\Pi_3)\oplus\iota_{\Pi_3}: Z=\Lambda^5T^*M\to TM\oplus\Lambda^2T^*M=A$ is the upper-right block. Hence, the twist automorphism is a composition of a frame change $\Psi_m = \begin{pmatrix}
m  & 0 \\
0 & \tilde{m}
\end{pmatrix}$ and a $\beta$-transformation.

Similarly for the decomposition $A = TM \oplus \Lambda^5 T^*M$ and $Z = \Lambda^2 T^*M$ as
\begin{align}
    \Psi_{\Pi} &= \begin{pmatrix}
       \begin{pmatrix}1&\Pi_6+\Pi_3\circledast\Pi_3\\0&1\end{pmatrix}&\begin{pmatrix}\Pi_3\\0\end{pmatrix}\\
       \begin{pmatrix}0&\iota_{\Pi_3}\end{pmatrix}&1
    \end{pmatrix}\nonumber\\
    &= \begin{pmatrix}1&0\\\begin{pmatrix}0&\iota_{\Pi_3}\end{pmatrix}&1\end{pmatrix}\begin{pmatrix}1&\begin{pmatrix}\Pi_3\\0\end{pmatrix}\\0&1\end{pmatrix}\begin{pmatrix}m&0\\0&1\end{pmatrix}\, ,\nonumber\\
    \Psi_{\Pi}^{-1} &=\begin{pmatrix}
      \begin{pmatrix}1&-\Pi_6+\Pi_3\circledast\Pi_3\\0&1\end{pmatrix}&\begin{pmatrix}-\Pi_3\\0\end{pmatrix}\\
      \begin{pmatrix}0&-\iota_{\Pi_3}\end{pmatrix}&1
    \end{pmatrix}\, ,
\end{align}
where $m: A = TM \oplus \Lambda^5 T^*M \to A = TM \oplus \Lambda^5 T^*M$ is a map of the block form
\begin{equation}
    m = \begin{pmatrix}
        1 & \Pi_6 + \Pi_3 \circledast \Pi_3 \\
        0 & 1
    \end{pmatrix} \, , \qquad \qquad \qquad m^{-1} = \begin{pmatrix}
        1 & - \Pi_6 - \Pi_3 \circledast \Pi_3 \\
        0 & 1
    \end{pmatrix} \, ,
\end{equation}
and $\Pi_3$ is considered as a map $\Pi_3 \oplus 0: Z = \Lambda^2 T^*M \to TM \oplus \{ 0 \} \subset TM \oplus \Lambda^5 T^*M = A$. Hence, the twist automorphism is a composition of a frame change and a $\beta$-transformation, followed by a lower-triangular transformation. Note that the form of $m$ is also a $\beta$-transformation on $\Lambda^5 T^*M$, but it acts as a frame change in the direct sum $TM \oplus \Lambda^5 T^*M$.

Twist matrix $\Psi_m$ does not mix the constituent bundles. The intermediate frame change gives the elements below, where we set $\tilde{m} = \tilde{m}^{-1} = 1$ in $\Psi_m$ as above twist matrix indicates:
\begin{align}
    [U, V]'_A &= m^{-1} [m U, m V]_A \, , \nonumber\\
    [\omega, \eta]'_Z &= [\omega,\eta]_Z \, , \nonumber\\
    H'(U, V) &= H(m U, m V) \, , \nonumber\\
    R'(\omega, \eta) &= m^{-1} R(\omega, \eta) \, , \nonumber\\
    \mathcal{L}'_U \omega &= \mathcal{L}_{m U} \omega \, , \nonumber\\
    \mathcal{K}'_V \eta &= \mathcal{K}_{m V} \eta \, , \nonumber\\
    \tilde{\mathcal{L}}'_{\omega} V &= m^{-1} \tilde{\mathcal{L}}_{\omega} m V \, , \nonumber\\
    \tilde{\mathcal{K}}'_{\eta} U &= m^{-1} \tilde{\mathcal{K}}_{\eta} m U \, .
\end{align}
Here we presented the result for the most general case where the initial bracket has all the terms, where in the above cases some of these are initially zero so that their primed versions are also zero. Combining the factors in the above order, the complete data follow by taking the corresponding components of the bracket transformed by $\Psi_{\Pi}$ as in Section 4. We therefore do not reproduce the resulting expressions explicitly. Note that both frame changes acting on the direct sums are actually themselves $\beta$-transformations when considered at the individual summands. 

In principle, one can check every compatibility condition presented in Section 2 for the new resulting brackets, calculus and tilde-calculus elements now in the presence of $H$- or $R$-twists. With these decompositions $E_{6(6)}$ exceptional Drinfel'd algebra is a metric-Bourbaki algebroid now coming from a \textit{proto} metric-Bourbaki bialgebroid structure induced from a twist procedure given respectively by a combination of frame change and a $\beta$-transformation and, in the second case, a lower-triangular transformation. Hence it is again an exceptional Drinfel'd algebroid; but since there are $R$- or $H$-twists for these decompositions one does not have a matched pair structure. The above constructions show that the different decompositions of the $E_{6(6)}$ exceptional tangent bundle can be accommodated within a single algebroid framework. For the decomposition considered in Section~4, the two constituent bundles form a metric-Bourbaki bialgebroid, whereas the alternative decompositions considered in this section naturally give rise to proto metric-Bourbaki bialgebroids with non-vanishing $H$- or $R$-twists. Nevertheless, in each case the corresponding Drinfel'd double reproduces the same full Roytenberg bracket on the bundle $E$. According to the generalized notion introduced above, these twisted doubles may therefore also be regarded as exceptional Drinfel'd algebroids. In this sense, the bialgebroid and proto bialgebroid descriptions should not be viewed as defining different exceptional algebroids, but rather as different decompositions of the same underlying $E_{6(6)}$ exceptional Drinfel'd algebroid. The $H$- and $R$-twists encode the decomposition-dependent failure of the corresponding summands to be subalgebroids, while the structure of the Drinfel'd double recovers the same exceptional Drinfel'd algebroid.

\section{Conclusion}

In this work, we have extended the framework of exceptional Drinfel'd algebroids to the setting of proto metric-Bourbaki bialgebroids and applied this construction to the $E_{6(6)}$ exceptional Drinfel'd algebra. Within the general formalism of calculus on algebroids, metric-Bourbaki algebroids arise as Drinfel'd doubles of compatible constituent algebroids, while the introduction of $H$- and $R$-twists allows one to incorporate decompositions for which the individual summands are no longer subalgebroids of the double. This provides a natural extension of the exceptional Drinfel'd algebroid framework from bialgebroids to proto bialgebroids.

For the natural decomposition $TM \oplus \bigl( \Lambda^2 T^*M \oplus \Lambda^5 T^*M \bigr)$ of the $E_{6(6)}$ exceptional tangent bundle, we have shown that a twist procedure on the exceptional Courant bracket is realized as the Drinfel'd double bracket of a metric-Bourbaki bialgebroid. The twist automorphism is governed by the generalized multivector map $\Pi$, whose components involve the trivector $\Pi_3$ and the higher multivector combination $\Pi_6 + \Pi_3 \circledast \Pi_3$. The generalized Nambu-Poisson-type and mixed compatibility conditions ensure that $\Pi$ intertwines the transformed bracket on the form sector with the Lie bracket on vector fields, so that the induced $R$-twist vanishes. The corresponding differential identities relate this frame independent construction to the algebraic data of the $E_{6(6)}$ exceptional Drinfel'd algebra, which is recovered as the constant-frame realization of the resulting exceptional Drinfel'd algebroid.

We have further shown that the alternative decompositions of the same exceptional tangent bundle are naturally described within the proto bialgebroid framework. The intrinsic coupling between the 2-form and 5-form sectors, which forms part of the constituent bracket in the natural decomposition, appears instead as a non-vanishing $H$- or $R$-twist in the alternative decompositions. These twists measure the decomposition-dependent failure of the corresponding constituent bundles to close under the bracket. Consequently, the metric-Bourbaki bialgebroid and proto metric-Bourbaki bialgebroid descriptions provide different realizations of the same underlying exceptional algebroid structure. This demonstrates concretely that exceptional Drinfel'd algebroids admit a natural extension to the proto bialgebroid setting and provides a unified framework for the different decompositions of the $E_{6(6)}$ exceptional tangent bundle.

Several directions remain open. The generalized Nambu-Poisson-type and mixed compatibility conditions arising from the $E_{6(6)}$ twist deserve a systematic study independently of their exceptional geometric origin. It would also be interesting to investigate whether analogous bialgebroid and proto bialgebroid realizations persist for higher exceptional groups \cite{sakatani2021extended}, where additional components of the exceptional tangent bundle suggest the appearance of more general algebroid structures, including the recently proposed $Y$-algebroids \cite{hulik2024algebroids}, anti-commutable algebroids \cite{dereli2021anti} and their doubles. Moreover, the global counterparts of the exceptional Drinfel'd algebroids considered here remains an important question. Extending the preliminary exceptional Drinfel'd rackoid construction developed previously for the $SL(5)$ case to $E_{6(6)}$, and more generally understanding the global counterparts of proto metric-Bourbaki bialgebroids, including these rackoids and Nambu-Lie groupoids \cite{das2020multiplicative}, may provide a suitable framework for addressing global aspects of exceptional generalized geometry. Finally, extending the present framework to Jacobi-Lie and Nambu-Jacobi settings may provide a unified geometric description of generalized dualities encompassing both T-duality and U-duality.

\section*{Acknowledgements}

KD was supported by Scientific and Technological Research Council of Turkey (TUBITAK) under the Grant Number 124F415. The authors thank TUBITAK for their supports. The authors acknowledge the use of ChatGPT for language editing during the final stages of manuscript preparation.

\bibliographystyle{unsrt}
\bibliography{bibliography}

\end{document}